\documentclass[11pt,a4paper]{article}
\newcommand{\mytitle}{Completeness for Modal Counting on Several Frame Classes}
\usepackage[T1]{fontenc}
\usepackage{amsmath,amsthm,amssymb}
\usepackage{newtxtext,newtxmath}
\usepackage{microtype}

\numberwithin{equation}{section}

\usepackage[
    margin=28mm,
    headheight=14pt
]{geometry}

\usepackage[
    indent=0pt,
    skip=0.3\baselineskip plus 1pt minus 1pt
]{parskip}

\usepackage{booktabs,tabularx,array}
\usepackage{enumitem}
\usepackage{algorithm,algpseudocode}
\algrenewcommand\algorithmicrequire{\textbf{Input}}
\algrenewcommand\algorithmicensure{\textbf{Output}}
\usepackage{etoolbox}
\usepackage{needspace,placeins}

\setlist[enumerate]{
    labelsep=0.5em,      
    listparindent=0pt,   
    itemsep=2pt,         
    parsep=3pt,          
    topsep=3pt,          
    partopsep=0pt,        
    leftmargin=1.9em     
}
\setlist[enumerate,1]{
    label=(\arabic*)      
}

\setlist[itemize]{
    labelsep=0.5em,      
    listparindent=0pt,   
    itemsep=2pt,         
    parsep=3pt,          
    topsep=3pt,          
    partopsep=0pt,        
    leftmargin=1.6em     
}

\usepackage{float}
\usepackage{graphicx,tikz}
\usetikzlibrary{
    arrows.meta,
    positioning,
    calc
}

\usepackage[
    backend=biber,
    style=numeric,
    sorting=nyt,
    useprefix=true
]{biblatex}
\usepackage{xurl}
\usepackage[
    colorlinks=true,
    linkcolor=blue!45!black,
    citecolor=blue!45!black,
    urlcolor=blue!45!black
]{hyperref}

\hypersetup{
    pdftitle={\mytitle},
    pdfsubject={Comparative cardinality, guarded stabilization, and completeness}
}

\newtheoremstyle{mytheorem}   
    {5pt}                   
    {5pt}                   
    {\itshape}              
    {0pt}                   
    {\bfseries}             
    {.}                     
    {0.5em}                 
    {}                      

\newtheoremstyle{mydefinition}
    {5pt}
    {5pt}
    {\normalfont}           
    {0pt}
    {\bfseries}
    {.}
    {0.5em}
    {}

\theoremstyle{mytheorem}
\newtheorem{theorem}{Theorem}[section]
\newtheorem{lemma}[theorem]{Lemma}
\newtheorem{proposition}[theorem]{Proposition}
\newtheorem{corollary}[theorem]{Corollary}

\theoremstyle{mydefinition}
\newtheorem{definition}[theorem]{Definition}
\newtheorem{example}[theorem]{Example}
\newtheorem{notation}[theorem]{Notation}

\usepackage{xparse}

\NewDocumentCommand{\C}{>{\SplitArgument{1}{,}}m}{\Caux#1}
\newcommand{\Caux}[2]{\# #1\succsim\# #2}

\newcommand{\Lang}{\mathcal L}
\newcommand{\B}{\mathsf B}
\newcommand{\T}{\mathsf{T}}
\newcommand{\D}{\mathsf{D}}
\newcommand{\M}{\mathbb{M}}
\newcommand{\Pc}{\mathsf{P}}

\newcommand{\Kf}{\mathsf{K}^{\mathrm{fin}}(\#)}
\newcommand{\Ki}{\mathsf{K}(\#)}
\newcommand{\CA}{\mathsf{CA}}
\newcommand{\Bf}{\mathsf{B}^{\mathrm{fin}}(\#)}
\newcommand{\Bi}{\mathsf{B}(\#)}
\newcommand{\Ef}{\mathsf{KC5}^{\mathrm{fin}}(\#)}
\newcommand{\Ei}{\mathsf{KCF5}(\#)}
\newcommand{\Hf}{\mathsf{KG4}^{\mathrm{fin}}(\#)}
\newcommand{\Hi}{\mathsf{KGF4}(\#)}
\newcommand{\ML}{\mathrm{ML}(\#)}
\newcommand{\4}{\mathsf{4}}
\newcommand{\5}{\mathsf{5}}

\newcommand{\Inf}{\Diamond_{\infty}}
\newcommand{\Fin}{\neg\Diamond_{\infty}}

\newcommand{\GS}{\mathsf{GS}}

\newcommand{\FC}{\mathsf{FC}}

\newcommand{\Card}{\mathsf{Card}}
\newcommand{\PP}{\mathcal{P}}
\newcommand{\cl}{\mathrm{cl}}
\newcommand{\Next}{\mathbf{Next}}
\newcommand{\G}{\mathcal{G}}

\newcommand{\sem}[1]{\llbracket #1 \rrbracket}

\usepackage{fancyhdr}
\title{\bfseries \mytitle}
\author{Jiaxi Feng}
\date{}

\begin{document}
\maketitle
\vspace{-1.2em}

\begin{abstract}
    We give sound and weakly complete axiomatizations of modal logic with counting for transitive, Euclidean, and symmetric frames, in both the finite and the image-finite cases.
    The transitive and Euclidean systems include new axioms governing comparisons.
    To prove completeness, we construct weighted countermodels and change their weights if needed while preserving all comparisons.
    Indeed, we give a construction by stages for exact realizations under a class of first-order frame conditions.
    Moreover, validity and satisfiability are decidable for all three classes.
    With an infinity modality, the axiomatizations and decidability results extend to the corresponding classes with arbitrary successor sets.

\end{abstract}

\section{Introduction}\label{sec:intro}
In basic modal logic, we can say very little about how many successors a world has.
Modal logic with counting ($\ML$) replaces the usual modality $\Diamond$ with a binary modality $(\C{\cdot,\cdot})$.
While $\Diamond\varphi$ says that some successor satisfies $\varphi$, the formula $(\C{\varphi,\psi})$ says that at least as many successors satisfy $\varphi$ as satisfy $\psi$.
We can define $\Diamond\varphi$ as $(\C{\varphi,\bot})\wedge\neg(\C{\bot,\varphi})$.
Thus, $\ML$ can express everything in basic modal logic and can also compare how many successors satisfy different formulas.
Earlier comparative modalities were studied by \textcite{vanderHoekdeRijke1993} and \textcite{vanderHoek1996}, and \textcite[Section~7]{vanBenthemIcard2023} formulate $\ML$ in its current notation and study its model theory.

Because the language of $\ML$ is richer, basic modal axioms are not enough for completeness, and we need new axioms.
Following early axiomatizations of comparative modalities on equivalence and image-finite serial frames by \textcite{vanderHoekdeRijke1993} and \textcite{vanderHoek1996}, \textcite[Sections~3--4]{FuZhao2025} give sound and weakly complete axiom systems for $\ML$ on several classes of frames with finite successor sets: unrestricted, reflexive, equivalence, and transitive Euclidean frames (with or without seriality).
Adding a modality for infinitely many successors, they also axiomatize the class of all Kripke frames \cite[Section~5]{FuZhao2025}.
However, they leave transitivity open \cite[Section~6]{FuZhao2025} and do not treat symmetry or Euclideanness separately.

For transitive and Euclidean frames, the usual modal axioms still do not capture their effects on counting.
For transitive frames, we add a new scheme called \textit{guarded stabilization} $(\GS)$ in addition to $(\4)$, saying that if a world has a successor satisfying a formula $\gamma$, then it has a $\gamma$-successor whose own $\gamma$-successors all agree on any given comparison.
For Euclidean frames, adding $(\5)$ is also not enough, so we add \textit{comparison agreement} $(\CA)$, saying that any two successors of the same world agree on every comparison.
\begin{itemize}
    \item
    \textit{Guarded Stabilization $(\GS)$.} $\Diamond\gamma\to\Diamond\bigl(\gamma\wedge[\Box(\gamma\to\alpha)\vee\Box(\gamma\to\neg\alpha)]\bigr)$.
    \item
    \textit{Comparison Agreement $(\CA)$.} $\Diamond\alpha\to\Box\alpha$.
\end{itemize}
Here $\alpha$ is any formula of the form $(\C{\varphi,\psi})$.
By contrast, for symmetric frames the usual axiom $(\B)$ suffices.
However, combining conditions such as reflexivity and transitivity may require axioms beyond $\T+(\4)+\GS$.

To prove weak completeness, we start with an unprovable formula, and seek a Kripke model in which it is false with the arrows satisfy the required frame conditions.
We first build a model whose arrows carry numbers, called weights, rather than building a Kripke model directly.
An arrow of weight $2$ counts its target twice, and a missing arrow has weight $0$.
Thus, the count for a formula at a world is the sum of the weights on its outgoing arrows to worlds where that formula holds.
We call a model of this kind a \textit{weighted model}, and the worlds together with the weights a \textit{weighted frame}.

To turn a weighted model back into a Kripke model, we replace each world with a set of copies.
An arrow of weight $2$ becomes ordinary arrows to two copies of the target world.
In general, every copy of a world $u$ sees $k$ copies of a world $v$, where $k$ is the weight from $u$ to $v$.
A Kripke frame built in this way is an \textit{exact realization} of the weighted frame.
However, constructing an exact realization can be hard or even impossible under additional frame conditions.
For example, if a copy of $x$ sees a copy of $y$ in a transitive frame, then every successor of that copy of $y$ must also be a successor of the copy of $x$.
But the weights at $x$ may allow too few successors.
Nevertheless, if an exact realization exists, we give each copy the same propositional values as its original.
Then every formula has the same truth value at the copy as at the original.

Our approach to completeness has two main advantages.
First, we simplify the completeness construction of \textcite{FuZhao2025} by constructing the weighted model without an intermediate measure model.
This lets us choose the arrows to meet the frame conditions.
Second, we show how to change weights when needed so that the new counts can be realized and all comparisons are preserved.
Our method also recovers earlier completeness results.

There are two main contributions in this paper.
First, we give complete axiomatizations of modal logic with counting for transitive, Euclidean, and symmetric frames with finite successor sets.
Second, we find a general construction by stages for exact realizations under a class of first-order frame conditions.
In particular, we settle the question of transitivity left open by \textcite[Section~6]{FuZhao2025}.
Moreover, the completeness proofs provide simple decision procedures for validity and satisfiability.\footnote{On unrestricted frames and on reflexive, serial, and several transitive Euclidean classes, \textcite[Section~7]{vanBenthemIcard2023} and \textcite{FuZhao2024} already prove decidability using normal forms and reductions to ordinary modal logic.
Although these methods may provide more explicit complexity bounds, our decision procedure follows directly from the completeness construction.}
In the appendix, we add an infinity modality and extend the completeness and decidability results to the corresponding classes with arbitrary successor sets.

The paper is organized as follows.
Section~\ref{sec:pre} introduces the language, weighted semantics, and axiom systems.
Section~\ref{sec:real} gives the construction by stages and shows how to change weights while preserving comparisons.
Sections~\ref{sec:model} and~\ref{sec:complete} construct the weighted countermodels and prove completeness.
Section~\ref{sec:decidable} presents the decision procedures, and Section~\ref{sec:conclusion} discusses combinations of frame conditions and open questions.
Appendix~\ref{app:infinite} treats the extended language with the infinity modality.

\section{Language and Axioms}\label{sec:pre}
\subsection{Language and Semantics}

Let $\mathrm{Prop}=\{p_0,p_1,\ldots\}$, and let $\Lang_\#$ be the language of $\ML$.
For $p\in\mathrm{Prop}$, the formulas of $\Lang_\#$ are generated by
$$\varphi ::= p\mid\top\mid\bot\mid\neg\varphi\mid(\varphi\wedge\varphi)\mid(\C{\varphi,\varphi}).$$
Use Boolean abbreviations as usual.
Define $(\#\varphi\succ\#\psi):=(\C{\varphi,\psi})\wedge\neg(\C{\psi,\varphi})$, $\Diamond\varphi:=(\#\varphi\succ\#\bot)$, and $\Box\varphi:=\neg\Diamond\neg\varphi$.

\begin{definition}[(Finite) weighted frames and models]\label{def:weighted-model}
    Let $W$ be a nonempty finite set and let $S:W\times W\to\mathbb N$.
    We call $(W,S)$ a \textit{weighted frame}.
    Given $V:\mathrm{Prop}\to\wp(W)$, we call $(W,S,V)$ a \textit{weighted model}.
\end{definition}

\begin{notation}[Matrix notation]\label{not:weight-matrix}
    Let $(W,S)$ be a weighted frame.
    Fix an ordering $w_1,\ldots,w_n$ of $W$.
    We denote the matrix $(S(w_i,w_j))_{1\le i,j\le n}$ by $S$.
    Row $i$ corresponds to the source $w_i$, and column $j$ to the target $w_j$.
\end{notation}

\begin{example}\label{ex:weighted-matrix}
    Let $W=\{x,y,z\}$ and let $S,V$ be as in Figure~\ref{fig:weighted-matrix}.
    We can see how to use a matrix to represent the weighted frame $(W,S)$.
    \begin{figure}[H]
    \centering
    \begin{tikzpicture}[
        world/.style={circle,fill,inner sep=1.6pt},
        arrow/.style={-{Latex[length=1.6mm]},shorten <=1pt,shorten >=1pt},
        weight/.style={font=\small,fill=white,inner sep=1pt}
    ]
        \node at (-1.25,.8) {$S=\bordermatrix{&x&y&z\cr x&1&2&1\cr y&0&0&3\cr z&1&0&0\cr}$};
        \node[world,label=above right:{$x:\varnothing$}] (x) at (3,1.7) {};
        \node[world,label=below:{$y:\{p\}$}] (y) at (1.4,0) {};
        \node[world,label=below:{$z:\{p\}$}] (z) at (4.6,0) {};
        \draw[arrow] (x) -- node[weight,above left] {$2$} (y);
        \draw[arrow] (x) to[bend left=15] node[weight,above right] {$1$} (z);
        \draw[arrow] (z) to[bend left=15] node[weight,below left] {$1$} (x);
        \draw[arrow] (y) -- node[weight,above] {$3$} (z);
        \draw[arrow] (x) edge[loop above,min distance=6mm] node[weight,above] {$1$} (x);
    \end{tikzpicture}
    \caption{A weighted model and its matrix.}\label{fig:weighted-matrix}
\end{figure}
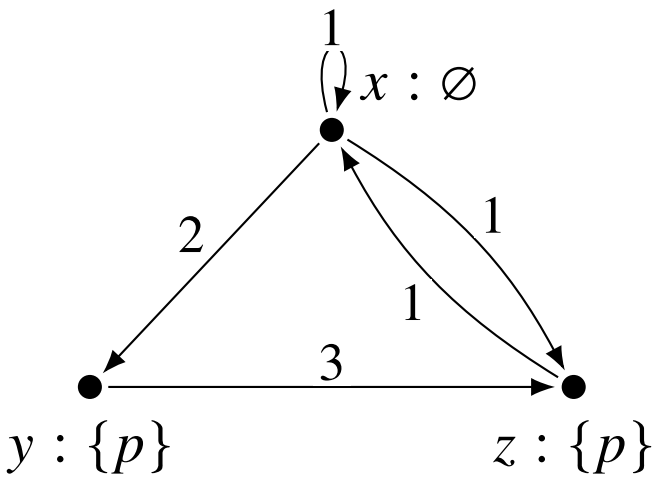
\end{example}

The \textit{support relation} $R_S$ is defined by $xR_Sy$ iff $S(x,y)>0$.
For any relation $R$, let $R(x):=\{y\mid xRy\}$.
For a model $\M$, let $\sem{\varphi}^{\M}:=\{x\in W\mid \M,x\models\varphi\}$, omitting $\M$ when the model is clear.
For $A\subseteq W$, let $s_x(A):=\sum_{u\in A}S(x,u)$.

For a weighted model $(W,S,V)$, $(W,S,V),x\models p$ iff $x\in V(p)$.
The Boolean clauses are the usual ones, and the comparison clause is
$$(W,S,V),x\models(\C{\varphi,\psi})\iff s_x(\sem{\varphi})\ge s_x(\sem{\psi}).$$
For a Kripke model $(W,R,V)$, let $s_x(A):=|R(x)\cap A|$ and use the same clause.
$$(W,R,V),x\models(\C{\varphi,\psi})\iff|R(x)\cap \sem{\varphi}|\ge|R(x)\cap \sem{\psi}|.$$
When $W$ is finite, the Kripke model can be viewed as a weighted model with $S(x,y)=1$ if $xRy$ and $S(x,y)=0$ otherwise.

Let $(W,S,V)$ be any weighted model.
Since $s_x(\varnothing)=0$ and $s_x(A)>0$ iff $R_S(x)\cap A\ne\varnothing$, the modalities $\Diamond$ and $\Box$ behave as they do in the Kripke model $(W,R_S,V)$.
The clauses for $\Diamond$ and $\Box$ just use the support relation, while only the comparison clause uses the weights.

A Kripke frame is \textit{image-finite} if $R(x)$ is finite for each $x$.
A relation $R$ is symmetric if $xRy\Rightarrow yRx$, transitive if $xRy\wedge yRz\Rightarrow xRz$, and Euclidean if $xRy\wedge xRz\Rightarrow yRz$ for all $x,y,z\in W$.
It is reflexive if $xRx$ for each $x\in W$, and serial if $R(x)\ne\varnothing$ for each $x\in W$.
In Section~\ref{sec:real}, we study exact realization under a class of first-order conditions on $R$, including all listed above.

For a frame $F$, let $F\models\varphi$ mean that $\varphi$ holds at every point under every valuation.
For a set $\Sigma$ of schemes, $F\models\Sigma$ means that each instance of each scheme is valid on $F$.
The expression $\models_{\mathcal C}\varphi$ means $F\models\varphi$ for all $F\in\mathcal C$.
We use $\vdash_H\varphi$ for derivability in $H$.
Soundness for $\mathcal C$ is the implication $\vdash_H\varphi\Rightarrow\models_{\mathcal C}\varphi$, and weak completeness is its converse.

\subsection{Axiom Systems}

For image-finite frames, we use the following version of the base system $\Kf$ of \textcite[Section~3.1]{FuZhao2025}.\footnote{Both versions axiomatize the same validities on image-finite frames by \textcite[Theorem~29]{FuZhao2025} and Theorem~\ref{thm:completeness}.
Appendix~\ref{app:axioms} also explains how to pass between the balance formulas with and without the zero case.}
It has the propositional tautologies and the following schemes.

\ (1) \textit{Normality.}
$\Box(\varphi\to\psi)\to(\Box\varphi\to\Box\psi)$.

\ (2) \textit{Invariance.}
$[\Box(\varphi\leftrightarrow\varphi')\wedge\Box(\psi\leftrightarrow\psi')]\to[(\C{\varphi,\psi})\leftrightarrow(\C{\varphi',\psi'})]$.

\ (3) \textit{Totality.}
$(\C{\varphi,\psi})\vee(\C{\psi,\varphi})$.

\ (4) \textit{Comparison Transitivity.}
$[(\C{\varphi,\psi})\wedge(\C{\psi,\chi})]\to(\C{\varphi,\chi})$.

\ (5) \textit{Monotonicity.}
$\Box(\varphi\to\psi)\to(\C{\psi,\varphi})$.

\ (6) \textit{Nonnegativity.} $\C{\varphi,\bot}$.

\ (7) \textit{Finite Cancellation.}
Let $\bar\varphi=(\varphi_1,\ldots,\varphi_m)$ and $\bar\psi=(\psi_1,\ldots,\psi_m)$, with $m\ge1$.
We count true entries by position.
Let $[m]=\{1,\ldots,m\}$.
For $0\le k\le m$, define
$$N_k(\bar\varphi):=\bigvee_{\substack{J\subseteq[m]\\|J|=k}}\left(\bigwedge_{i\in J}\varphi_i\wedge\bigwedge_{i\in[m]\setminus J}\neg\varphi_i\right).$$
The formula $\bar\varphi E\bar\psi:=\bigvee_{k=0}^m(N_k(\bar\varphi)\wedge N_k(\bar\psi))$ says that the two lists have the same number of true formulas, counting repetitions.
For example, $(p,q)E(p\vee q,p\wedge q)$ holds under every assignment.
For each $m\ge 1$, the scheme is
$$\FC_m\colon\left[\Box(\bar\varphi E\bar\psi)\wedge\bigwedge_{i=1}^{m-1}(\C{\varphi_i,\psi_i})\right]\to(\C{\psi_m,\varphi_m}).$$
An empty conjunction is $\top$.
The rules of $\Kf$ are \textit{Modus Ponens} and \textit{Necessitation}.

Finite Cancellation expresses a restriction that additivity places on comparisons.
Let $a_i$ and $b_i$ be the finite counts at $x$ of $\varphi_i$ and $\psi_i$, respectively.
In each sum of counts, a successor contributes $1$ for each formula in the list that it satisfies.
If $\Box(\bar\varphi E\bar\psi)$ holds at $x$, each successor satisfies equally many formulas in the two lists, so $\sum_{i=1}^ma_i=\sum_{i=1}^mb_i$, which means $b_m-a_m=\sum_{i=1}^{m-1}(a_i-b_i)$.
Thus, if $a_i\ge b_i$ for all $i<m$, then $b_m\ge a_m$, as $\FC_m$ requires.
In Section~\ref{sec:rep-comparisons}, we use Finite Cancellation together with the other comparison axioms to obtain additive weights that represent the comparisons.

We use the following additional schemes.
Here $\alpha$ is any weak comparison $(\C{\varphi,\psi})$, $\beta$ is any strict comparison $(\#\varphi\succ\#\psi)$, and $\gamma$ is any formula.
\begin{itemize}
    \item
    \textit{Seriality $(\D)$.} $\Diamond\top$.
    \item
    \textit{Reflexivity $(\T)$.} $\Box\varphi\to\varphi$.
    \item
    \textit{Symmetry $(\B)$.} $\varphi\to\Box\Diamond\varphi$.
    \item
    \textit{Transitivity $(\4)$.} $\Box\varphi\to\Box\Box\varphi$.
    \item
    \textit{Euclideanness $(\5)$.} $\Diamond\varphi\to\Box\Diamond\varphi$.
    \item
    \textit{Persistence $(\Pc_{\ge})$.} $\alpha\to\Box\alpha$.
    \item
    \textit{Strict Persistence $(\Pc_>)$.} $\beta\to\Box\beta$.
    \item
    \textit{Guarded Stabilization $(\GS)$.} $\Diamond\gamma\to\Diamond\bigl(\gamma\wedge[\Box(\gamma\to\alpha)\vee\Box(\gamma\to\neg\alpha)]\bigr)$.
    \item
    \textit{Comparison Agreement $(\CA)$.} $\Diamond\alpha\to\Box\alpha$.
\end{itemize}

Table~\ref{tab:systems} lists the systems of \textcite[Sections~3--4]{FuZhao2025} together with the three systems introduced here.
Each system extends $\Kf$ by the schemes in the last column.
The frame classes in the table are restricted to image-finite frames.

\begin{table}[htbp]
    \centering
    \renewcommand{\arraystretch}{1.12}
    \begin{tabular}{@{}lll@{}}
        \toprule
        System & Frame condition & Added to $\Kf$ \\
        \midrule
        $\Kf$ & Unrestricted & --- \\
        $\mathsf{T}^{\mathrm{fin}}(\#)$ & Reflexive & $(\T)$ \\
        $\mathsf{K45}^{\mathrm{fin}}(\#)$ & Transitive and Euclidean & $(\Pc_{\ge})+(\Pc_>)$ \\
        $\mathsf{KD45}^{\mathrm{fin}}(\#)$ & Serial, transitive and Euclidean & $(\Pc_{\ge})+(\Pc_>)+(\D)$ \\
        $\mathsf{S5}^{\mathrm{fin}}(\#)$ & Equivalence relation & $(\Pc_{\ge})+(\Pc_>)+(\T)$ \\
        \midrule
        $\Bf$ & Symmetric & $(\B)$ \\
        $\Ef$ & Euclidean & $(\5)+(\CA)$ \\
        $\Hf$ & Transitive & $(\4)+(\GS)$ \\
        \bottomrule
    \end{tabular}
    \caption{Systems for image-finite frames.}\label{tab:systems}
\end{table}

\subsection{Soundness}

\begin{proposition}\label{prop:newsound}
    The base system $\Kf$ is sound on finite weighted frames and image-finite Kripke frames.
    The systems in Table~\ref{tab:systems} are sound on the corresponding image-finite Kripke frames.
\end{proposition}

\begin{proof}
    $\Kf$, $(\T)$, $(\D)$, $(\B)$, $(\4)$, $(\5)$, $\Pc_\ge$, $\Pc_>$ and the rules are checked in Appendix~\ref{app:axioms}.
    It remains to check $\CA$ and $\GS$.
    \begin{itemize}
        \item
        \textit{Comparison Agreement} $(\CA)$.
        Note that for all Euclidean frames, if $aRb$, then $R(a)\subseteq R(b)$.
        Indeed, if $c\in R(a)$, then $bRc$ by Euclideanness, so $c\in R(b)$.

        Let $\M=(W,R,V)$ be any model with $R$ Euclidean.
        Given any $\alpha=(\C{\varphi,\psi})$ and $x\in W$, suppose that $\M,x\models\Diamond\alpha$.
        Choose $y\in R(x)$ such that $\M,y\models\alpha$.
        For any $z\in R(x)$, Euclideanness implies $yRz$ and $zRy$.
        Hence, $R(y)\subseteq R(z)$ and $R(z)\subseteq R(y)$, so $R(y)=R(z)$.
        Since $\M,y\models\alpha$,
        $$|R(z)\cap\sem{\varphi}|=|R(y)\cap\sem{\varphi}|\ge|R(y)\cap\sem{\psi}|=|R(z)\cap\sem{\psi}|.$$
        Therefore, $\M,z\models\alpha$ for every $z\in R(x)$, which implies $\M,x\models\Box\alpha$.

        \item
        \textit{Guarded Stabilization} $(\GS)$.
        Note that for all transitive frames, if $aRb$, then $R(b)\subseteq R(a)$.
        Indeed, if $c\in R(b)$, then $aRc$ by transitivity, so $c\in R(a)$.

        Let $\M=(W,R,V)$ be any model with $R$ transitive.
        Given any formula $\gamma$, comparison $\alpha=(\C{\varphi,\psi})$, and $x\in W$, suppose that $\M,x\models\Diamond\gamma$.
        Suppose for a contradiction that $\M,x\not\models\Diamond(\gamma\wedge[\Box(\gamma\to\alpha)\vee\Box(\gamma\to\neg\alpha)])$.
        Let $Y:=R(x)\cap\sem{\gamma}$, which is nonempty since $x\models\Diamond\gamma$.
        For any $y\in Y$, neither $\Box(\gamma\to\alpha)$ nor $\Box(\gamma\to\neg\alpha)$ holds at $y$.
        Hence, $y$ has both a $\gamma\wedge\neg\alpha$-successor $y_0$ and a $\gamma\wedge\alpha$-successor $y_1$.

        By transitivity, $y_1,y_0\in R(x)$, so $y_1,y_0\in Y$.
        Let $u_0:=y_1$.
        Suppose $u_n\in Y$ has been chosen with $\M,u_n\models\alpha$.
        Choose $v_n\in R(u_n)\cap Y$ with $\M,v_n\models\neg\alpha$.
        Then choose $u_{n+1}\in R(v_n)\cap Y$ with $\M,u_{n+1}\models\alpha$.
        These choices are possible because every point of $Y$ has both an $\alpha$-successor and a $\neg\alpha$-successor in $Y$.
        Repeating this construction, we obtain $u_0Rv_0Ru_1Rv_1R\cdots$.

        Let $a_n:=|R(u_n)\cap\sem{\varphi}|$ and $b_n:=|R(u_n)\cap\sem{\psi}|$.
        For every $n\ge0$,
        $$a_n\ge b_n\ge|R(v_n)\cap\sem{\psi}|>|R(v_n)\cap\sem{\varphi}|\ge a_{n+1}.$$
        The first inequality follows from $\M,u_n\models\alpha$, and the strict inequality follows from $\M,v_n\models\neg\alpha$.
        The other two follow from $R(v_n)\subseteq R(u_n)$ and $R(u_{n+1})\subseteq R(v_n)$, respectively.
        Hence, $a_0>a_1>a_2>\cdots$, which contradicts the well-ordering of cardinals.
    \qedhere
    \end{itemize}
\end{proof}

Note that the proofs of $\CA$ and $\GS$ do not use image-finiteness.
These proofs also apply to arbitrary successor sets, as used in Appendix~\ref{app:infinite}.
The following example shows that $\GS$ is not derivable in $\Kf+(\4)$, and $\CA$ is not derivable in $\Kf+(\5)$.

\begin{example}[Incompleteness]\label{ex:extra-axioms}
    Let $\alpha=(\C{p,\neg p})$ in Figure~\ref{fig:disagreeing-rows}.
    With columns ordered as $x,y$, the rows at $x$ and $y$ are $(2,1)$ and $(1,2)$, respectively.
    Under the valuation shown in the figure, $x\models\alpha$ and $y\models\neg\alpha$.
    The support relation is universal, so $(\4)$ and $(\5)$ are valid on this weighted frame.
    \begin{itemize}
        \item
        At both points, $\Diamond\alpha$ holds and $\Box\alpha$ fails, so $\CA$ fails.
        \item
        With $\gamma=\top$, each point also has an $\alpha$-successor and a $\neg\alpha$-successor, so neither boxed disjunct in $\GS$ holds at any possible witness.
        Thus, $\GS$ fails.
    \end{itemize}

    \begin{figure}[H]
    \centering
    \begin{tikzpicture}[
        p/.style={circle,fill,inner sep=1.5pt},
        a/.style={-{Latex[length=1.6mm]},shorten <=1pt,shorten >=1pt},
        weight/.style={font=\small,fill=white,inner sep=1.05pt}
    ]
        \node[p,label=below:{$x:\{p\}$}] (x) at (-1.3,0) {};
        \node[p,label=below:{$y:\varnothing$}] (y) at (1.3,0) {};
        \draw[a] (x) to[bend left=16] node[weight,above] {$1$} (y);
        \draw[a] (y) to[bend left=16] node[weight,below] {$1$} (x);
        \draw[a] (x) edge[loop left,min distance=7.5mm,looseness=9] node[weight,left] {$2$} (x);
        \draw[a] (y) edge[loop right,min distance=7.5mm,looseness=9] node[weight,right] {$2$} (y);
    \end{tikzpicture}
    \caption{A weighted countermodel to $\GS$ and $\CA$.}\label{fig:disagreeing-rows}
\end{figure}
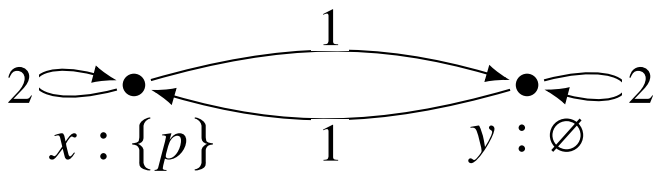

    Since the weighted frame validates $\Kf$, $\Kf+(\4)$ is incomplete for image-finite transitive frames, and $\Kf+(\5)$ is incomplete for image-finite Euclidean frames.
\end{example}

\subsection{Axioms on Weighted Frames}\label{sec:weighted-frame-axioms}

On a transitive Kripke frame, if $aRb$ and $bRa$, then $R(a)=R(b)$.
Hence, every comparison has the same truth value at $a$ and $b$, since they count the same successors.
On a weighted frame, however, two worlds may have the same successors but assign different weights to them.
Their comparisons may therefore differ, as in Example~\ref{ex:extra-axioms}.
We first group together worlds that can reach one another, then describe the conditions under which their comparisons agree.

\begin{definition}[Cluster]\label{def:cluster}
    Let $R$ be a transitive relation on $W$.
    The cluster of $x\in W$ is $C_x:=\{y\in W\mid x=y\text{ or }(xRy\wedge yRx)\}$.
    For distinct clusters $C,D$, let $C<D$ mean $xRy$ for some $x\in C$ and $y\in D$.
\end{definition}

The clusters of a weighted frame with transitive support are the clusters of its support relation $R_S$.
The clusters partition $W$, and $<$ is a strict partial order on them.
By transitivity, if $C<D$, then every world in $C$ sees every world in $D$.

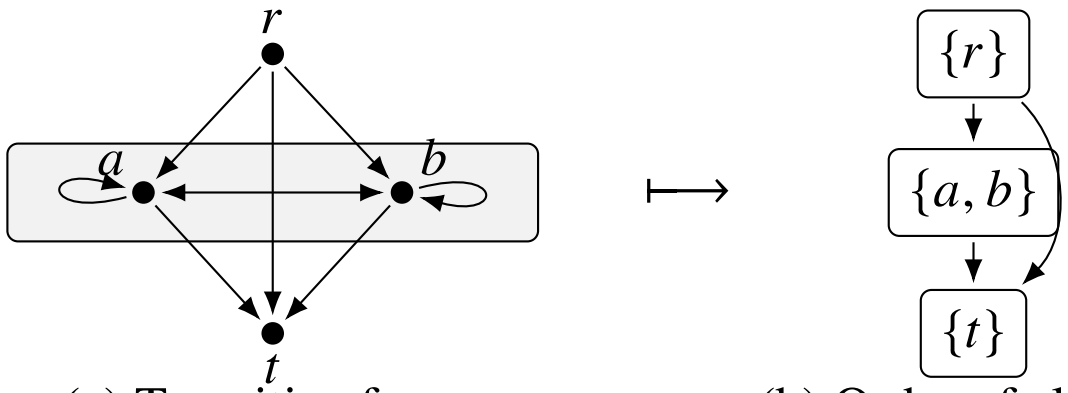
\begin{figure}[H]
    \centering
    \begin{tikzpicture}[
        x=.9cm,y=.77cm,
        p/.style={circle,fill,inner sep=1.5pt},
        a/.style={-{Latex[length=1.6mm]},shorten <=1pt,shorten >=1pt},
        both/.style={{Latex[length=1.6mm]}-{Latex[length=1.6mm]},shorten <=1pt,shorten >=1pt},
        every label/.style={font=\small,inner sep=1.4pt}
    ]
        \draw[rounded corners=2pt,fill=black!5] (-1.95,.64) rectangle (1.95,1.48);
        \node[p,label=above:$r$] (r) at (0,2.25) {};
        \node[p,label=above left:$a$] (a) at (-.95,1.06) {};
        \node[p,label=above right:$b$] (b) at (.95,1.06) {};
        \node[p,label=below:$t$] (t) at (0,-.15) {};
        \foreach \target in {a,b,t} \draw[a] (r) -- (\target);
        \foreach \source in {a,b} \draw[a] (\source) -- (t);
        \draw[both] (a) -- (b);
        \draw[a] (a) edge[loop left,min distance=6.2mm,looseness=9] (a);
        \draw[a] (b) edge[loop right,min distance=6.2mm,looseness=9] (b);
        \node[font=\small] at (0,-.81) {(a) Transitive frame};

        \node at (3.05,1.06) {$\longmapsto$};
        \node[draw,rounded corners=2pt,font=\small] (Cr) at (5.15,2.25) {$\{r\}$};
        \node[draw,rounded corners=2pt,font=\small] (Cab) at (5.15,1.06) {$\{a,b\}$};
        \node[draw,rounded corners=2pt,font=\small] (Ct) at (5.15,-.15) {$\{t\}$};
        \draw[a] (Cr) -- (Cab);
        \draw[a] (Cab) -- (Ct);
        \draw[a] (Cr) to[bend left=45] (Ct);
        \node[font=\small] at (5.15,-.81) {(b) Order of clusters};
    \end{tikzpicture}
    \caption{A transitive frame and the order of its clusters.}\label{fig:cluster-order}
\end{figure}

Figure~\ref{fig:cluster-order} shows a transitive frame and its order of clusters.
The worlds $a,b$ form a cluster, and $r,t$ form singleton clusters.

For $A,B\subseteq W$, let $A\succeq_x B$ mean $s_x(A)\ge s_x(B)$.
We use $\succ_x$ for the strict part of $\succeq_x$.
The next proposition describes what the axioms say about the support and these preorders.

\begin{proposition}[Weighted frame conditions]\label{prop:weighted-axioms}
    Let $(W,S)$ be a finite weighted frame.
    \begin{enumerate}
        \item
        $(W,S)\models\D$, $\T$, $\B$, $\4$ or $\5$ iff $R_S$ is serial, reflexive, symmetric, transitive or Euclidean, respectively.
        \item
        $(W,S)\models\{\Pc_{\ge},\Pc_{>}\}$ iff $xR_Sy$ implies $\succeq_x=\succeq_y$ for all $x,y\in W$.
        \item
        $(W,S)\models\CA$ iff $xR_Sy\wedge xR_Sz$ implies $\succeq_y=\succeq_z$ for all $x,y,z\in W$.
        \item
        If $R_S$ is transitive, then $(W,S)\models\GS$ iff $C_x=C_y$ implies $\succeq_x=\succeq_y$ for all $x,y\in W$.
    \end{enumerate}
\end{proposition}

\begin{proof}
    \begin{enumerate}
        \item
        Since $\Box$ and $\Diamond$ have their usual Kripke clauses with respect to $R_S$, it holds directly.
        \item
        $(\Rightarrow)$
        Suppose $(W,S)\models\{\Pc_{\ge},\Pc_{>}\}$.
        Let $xR_Sy$ and $A,B\subseteq W$.
        Choose a valuation $V$ with $V(p)=A$ and $V(q)=B$.
        By the two persistence schemes, $A\succeq_x B\Longrightarrow A\succeq_y B$ and $B\succ_x A\Longrightarrow B\succ_y A$.

        Since $A\not\succeq_u B$ iff $B\succ_u A$ for $u=x,y$, the second implication also states that $A\not\succeq_x B\Rightarrow A\not\succeq_y B$.
        Hence, $A\succeq_x B\iff A\succeq_y B$.
        Since $A,B$ were arbitrary, $\succeq_x=\succeq_y$.

        $(\Leftarrow)$
        Suppose $\succeq_x=\succeq_y$ whenever $xR_Sy$.
        Let $\M=(W,S,V)$ be arbitrary.
        For any $\varphi,\psi$, let $A=\sem{\varphi}$ and $B=\sem{\psi}$.
        For every $xR_Sy$,
        $$\M,x\models(\C{\varphi,\psi})\iff A\succeq_x B\iff A\succeq_y B\iff\M,y\models(\C{\varphi,\psi}).$$
        The same equivalence holds for strict comparisons, since $A\succ_u B$ means $A\succeq_u B$ and $B\not\succeq_u A$.
        Thus, $(W,S)\models\{\Pc_{\ge},\Pc_{>}\}$.

        \item
        $(\Rightarrow)$
        Suppose $(W,S)\models\CA$.
        Let $xR_Sy$, $xR_Sz$, and $A,B\subseteq W$.
        Choose $\M=(W,S,V)$ with $V(p)=A$ and $V(q)=B$, and let $\alpha=(\C{p,q})$.
        By $\CA$ and the two support edges,
        $$A\succeq_y B\Longrightarrow\M,x\models\Diamond\alpha\Longrightarrow\M,x\models\Box\alpha\Longrightarrow A\succeq_z B.$$
        Interchanging $y$ and $z$ proves the converse.
        Since $A,B$ were arbitrary, $\succeq_y=\succeq_z$.

        $(\Leftarrow)$
        Suppose $\succeq_y=\succeq_z$ whenever $xR_Sy$ and $xR_Sz$.
        Let $\M=(W,S,V)$ be arbitrary, let $\alpha=(\C{\varphi,\psi})$, and suppose $\M,x\models\Diamond\alpha$.
        Choose $y\in R_S(x)$ with $\M,y\models\alpha$.
        For every $z\in R_S(x)$, we have $\succeq_z=\succeq_y$.
        By the comparison clause, $\M,z\models\alpha$.
        Hence, $\M,x\models\Box\alpha$, so $(W,S)\models\CA$.

        \item
        Assume that $R_S$ is transitive.

        $(\Rightarrow)$
        Suppose $(W,S)\models\GS$.
        Suppose for a contradiction that $C_x=C_y=C$ but $\succeq_x\ne\succeq_y$.
        Choose $A,B\subseteq W$ with $A\succeq_x B$ and $A\not\succeq_y B$.
        Choose $\M=(W,S,V)$ with $V(p)=A$, $V(q)=B$, and $V(r)=C$.
        Let $\alpha=(\C{p,q})$.
        Then $\M,x\models\alpha$ and $\M,y\models\neg\alpha$.

        Since $x\ne y$, transitivity implies $vR_Sx$ and $vR_Sy$ for every $v\in C$.
        Thus, every $v\in C$ satisfies $\Diamond(r\wedge\alpha)\wedge\Diamond(r\wedge\neg\alpha)$.
        Hence, neither $\Box(r\to\alpha)$ nor $\Box(r\to\neg\alpha)$ holds at any point of $C$.
        Since $\sem{r}=C$ and $xR_Sy$,
        $$\M,x\models\Diamond r\wedge\neg\Diamond\bigl(r\wedge[\Box(r\to\alpha)\vee\Box(r\to\neg\alpha)]\bigr),$$
        contrary to $\GS$.

        $(\Leftarrow)$
        Suppose $\succeq_u=\succeq_v$ whenever $C_u=C_v$.
        Let $\M=(W,S,V)$ be arbitrary, let $\alpha=(\C{\varphi,\psi})$, and suppose $\M,x\models\Diamond\gamma$.
        Define $G:=R_S(x)\cap\sem{\gamma}$.
        Since $G\ne\varnothing$ and $W$ is finite, choose a maximal cluster $C$ among those meeting $G$, and choose $v\in C\cap G$.

        Let $u\in R_S(v)\cap\sem{\gamma}$.
        Since $xR_SvR_Su$, transitivity implies $u\in G$.
        If $C_u\ne C$, then $C<C_u$ and $u\in C_u\cap G$, contrary to the maximality of $C$.
        Hence, $R_S(v)\cap\sem{\gamma}\subseteq C$.

        For every $u\in C$, we have $\succeq_u=\succeq_v$, so $\M,u\models\alpha$ iff $\M,v\models\alpha$.
        If $\M,v\models\alpha$, then $\M,v\models\Box(\gamma\to\alpha)$.
        Otherwise, $\M,v\models\Box(\gamma\to\neg\alpha)$.
        Since $xR_Sv$ and $\M,v\models\gamma$,
        $$\M,x\models\Diamond\bigl(\gamma\wedge[\Box(\gamma\to\alpha)\vee\Box(\gamma\to\neg\alpha)]\bigr).$$
        Therefore, $(W,S)\models\GS$.
        \qedhere
    \end{enumerate}
\end{proof}

\section{Realization}\label{sec:real}
We ask when a weighted frame has an exact realization with given frame properties and how to construct one.
To realize it, we need to choose successors to satisfy the prescribed counts.
However, the frame conditions may force additional edges or successors.
A choice that satisfies the count at one point may lead to a conflict at another.
Hence, we arrange the possible extensions of each partial construction in a tree.
Finally, we show how to change the weights to obtain ones with an exact realization, while preserving the truth of every formula.

\subsection{Extending a Stage}\label{sec:extending-stage}

\begin{definition}[Exact realization]\label{def:exact-realization}
    Let $(W,S)$ be a weighted frame and let $(X,R)$ be a Kripke frame.
    For a surjection $\pi:X\to W$, let $X_u:=\pi^{-1}[\{u\}]$.
    We call the elements of $X_u$ the \textit{copies} of $u$.
    The triple $(X,R,\pi)$ is an \textit{exact realization} of $(W,S)$ if
    $$|R(a)\cap X_u|=S(\pi(a),u)\quad(a\in X,\ u\in W).$$
\end{definition}

To see what the desired construction must do, let us consider two possible requirements on the relations: transitivity and density\footnote{A relation $R$ is dense if $aRb\Rightarrow\exists t(aRt\wedge tRb)$ for all $a,b$.}.
Transitivity requires us to add $aRc$ whenever $aRb$ and $bRc$.
Density requires us to choose a point $t$ (an existing point or a new one) with $aRt$ and $tRb$ whenever $aRb$.
These examples suggest that a sufficiently general construction should be able to handle frame conditions of the following form.
Fix a finite weighted frame $(W,S)$ and let $\Sigma$ be any finite set of rules of the following form.\footnote{Adding witnesses to satisfy rules is also used in the chase in database theory \cite[Section~3]{FaginEtAl2005}.
    In our construction, witnesses may be existing or new copies, and each choice must respect the prescribed count bounds.}
$$\forall\bar x\left(A(\bar x)\to\bigvee_{i=1}^{m}\exists\bar y_i\,B_i(\bar x,\bar y_i)\right).$$
The antecedent $A$ and each $B_i$ are finite conjunctions of formulas of the forms $xRy$, $x=y$, and $x\ne y$.
Each tuple $\bar y_i$ may be empty, in which case the existential quantifier is omitted.
An empty conjunction is $\top$, and an empty disjunction is $\bot$.
When $m>1$, the rule allows us to choose which $B_i$ to satisfy.

Every universal first-order sentence involving only $R$ and equality can be expressed by finitely many rules of the above form.\footnote{First put the quantifier-free part in conjunctive normal form.
    In each clause, move every negated relation formula $\neg(xRy)$ to the antecedent as $xRy$, leaving the other formulas in the consequent.
    For example, consider the sentence
    $\forall x\forall y\forall z[(\neg(xRy)\vee\neg(yRz)\vee xRz)\wedge(\neg(xRy)\vee\neg(yRx)\vee x=y)]$.
    Its two clauses become $\forall x\forall y\forall z[(xRy\wedge yRz)\to xRz]$ and $\forall x\forall y\forall z[(xRy\wedge yRx)\to x=y]$.}
Some rules require a particular edge as soon as their antecedent holds.
We add all such edges before making the next choice.
Let $\PP\subseteq\Sigma$ consist of the rules whose consequent is $xRy$, $x=y$, $x\ne y$, or $\bot$, where $x,y$ are variables from $\bar x$.
We call these \textit{single-conclusion rules}.
For a finite set $Y$ and $F\subseteq Y\times Y$, let $\cl_Y(F)$ be the least relation on $Y$ containing $F$ and satisfying $\PP$, if it exists.\footnote{Appendix~\ref{app:realization-scope} characterizes the universal first-order conditions that can be expressed by single-conclusion rules.}

Fix $F\subseteq Y\times Y$.
We repeatedly add any missing edge required by a rule of $\PP$ whose antecedent holds.
This process will stop after at most $|Y|^2$ additions.
Let $T$ be any relation on $Y$ containing $F$ and satisfying $\PP$.
If $T$ contains all edges added so far, the antecedent of the next applied rule instance also holds in $T$, so its single consequent requires $T$ to contain the new edge.
By induction, the resulting relation is contained in every such $T$ and is therefore $\cl_Y(F)$ if it satisfies $\PP$.
If the resulting relation does not satisfy $\PP$, then, since all required edges have been added, some rule instance has a true antecedent and a false consequent $x=y$, $x\ne y$, or $\bot$.
Adding edges cannot repair this violation, so no relation on $Y$ containing $F$ satisfies $\PP$.

\begin{definition}
    Let $(W,S)$ be a weighted frame.
    Let $X$ be a finite set, $\pi:X\to W$, and $R\subseteq X\times X$.
    For $a\in X$ and $u\in W$, define $X_u:=\pi^{-1}[\{u\}]$ and $c_R(a,u):=|R(a)\cap X_u|$.
    \begin{itemize}
        \item
        The triple $(X,R,\pi)$ is a \textit{stage} if $\pi$ is onto, $R$ satisfies $\mathcal P$, and $c_R(a,u)\le S(\pi(a),u)$ for all $a\in X$ and $u\in W$.
        \item
        A point $a\in X$ is \textit{saturated} if $c_R(a,u)=S(\pi(a),u)$ for every $u\in W$.
        \item
        A \textit{completion} of a stage $(X,R,\pi)$ is an exact realization $(Y,T,\rho)$ of $(W,S)$ satisfying $\Sigma$ such that $X\subseteq Y$, $R\subseteq T$, and $\rho\upharpoonright X=\pi$.
    \end{itemize}
\end{definition}

\Needspace{10\baselineskip}
\begin{example}[Transitive realization]\label{ex:transitive-saturation}
    Let $W=\{a,b,c,d,e\}$, with rows and columns in order, and let
    $$S=\begin{pmatrix}0&1&1&2&2\\0&0&0&2&1\\0&0&0&1&2\\0&0&0&1&1\\0&0&0&1&1\end{pmatrix}.$$
    Require transitivity.
    In the following, (a) shows one copy of each world without any edge.
    In (b), add the successors prescribed at $a_0$, introducing $d_1,e_1$.
    The point $a_0$ is now saturated.
    In (c), saturate $b_0,c_0$ using the existing copies.
    For (d), let $R(d_i)=R(e_i)=\{d_0,e_0\}$ for $i=0,1$.
    The relation remains transitive, since $d_0,e_0$ are already successors of each point that sees a bottom copy.
    Each of (a)--(d) is a stage, and in (d) every point is saturated.
    Hence, (d) is a completion of the preceding stages.

    \begin{figure}[H]
    \centering
    \newcommand{\TransitiveStage}[2]{%
        \begin{tikzpicture}[
            x=.70cm,y=.76cm,
            point/.style={circle,fill,inner sep=1.4pt},
            arrow/.style={-{Latex[length=1.5mm]},shorten <=.7pt,shorten >=.7pt},
            both/.style={{Latex[length=1.5mm]}-{Latex[length=1.5mm]},shorten <=.7pt,shorten >=.7pt},
            old/.style={black!50,line width=.42pt},
            fresh/.style={blue!53!black,line width=.65pt},
            impossible/.style={red!70!black,dashed,line width=.8pt},
            root/.style={old},branches/.style={old},
            every label/.style={font=\footnotesize,inner sep=1.2pt}
        ]
            \useasboundingbox (-3,-.94) rectangle (2.9,3.26);
            \node[point,label=above:$a_0$] (a0) at (0,2.99) {};
            \node[point,label=left:$b_0$] (b0) at (-2.25,1.65) {};
            \node[point,label=right:$c_0$] (c0) at (2.25,1.65) {};
            \ifnum#1=3
                \node[point] (d0) at (-.79,0) {};
                \node[point] (e0) at (.79,0) {};
                \node[font=\footnotesize] at (-.79,-.76) {$d_0$};
                \node[font=\footnotesize] at (.79,-.76) {$e_0$};
            \else
                \node[point,label=below left:$d_0$] (d0) at (-.79,0) {};
                \node[point,label=below right:$e_0$] (e0) at (.79,0) {};
            \fi
            \ifnum#1>0
                \ifnum#1=1 \tikzset{root/.style={fresh}} \fi
                \node[point,label=below left:$d_1$] (d1) at (-2.29,.37) {};
                \node[point,label=below right:$e_1$] (e1) at (2.29,.37) {};
                \foreach \target in {b0,c0,d0,e0} \draw[arrow,root] (a0) -- (\target);
                \draw[arrow,root] (a0) to[bend left=15] (d1);
                \draw[arrow,root] (a0) to[bend right=15] (e1);
            \fi
            \ifnum#1>1
                \ifnum#1=2 \tikzset{branches/.style={fresh}} \fi
                \foreach \target in {d1,d0,e0} \draw[arrow,branches] (b0) -- (\target);
                \foreach \target in {d0,e0,e1} \draw[arrow,branches] (c0) -- (\target);
            \fi
            \ifnum#1=3
                \draw[both,fresh] (d0) -- (e0);
                \draw[arrow,fresh] (d1) -- (d0);
                \draw[arrow,fresh] (e1) -- (e0);
                \draw[arrow,fresh] (d1) to[out=-45,in=-150,looseness=1.02] (e0);
                \draw[arrow,fresh] (e1) to[out=-135,in=-30,looseness=1.02] (d0);
                \draw[arrow,fresh] (d0) edge[loop below,min distance=5.3mm,looseness=9] (d0);
                \draw[arrow,fresh] (e0) edge[loop below,min distance=5.3mm,looseness=9] (e0);
            \fi
            \ifnum#1>3
                \ifnum#1=4
                    \draw[arrow,fresh] (d1) edge[loop left,min distance=4.5mm,looseness=7] (d1);
                \else
                    \draw[arrow,old] (d1) edge[loop left,min distance=4.5mm,looseness=7] (d1);
                    \draw[arrow,fresh] (d1) to[out=-50,in=-150,looseness=1.05] (e0);
                    \draw[arrow,fresh] (e0) to[bend left=16] (d0);
                    \draw[arrow,impossible] (d1) -- (d0);
                \fi
            \fi
        \end{tikzpicture}\par
        {\footnotesize #2\par}%
    }
    \begin{minipage}[t]{.32\linewidth}\centering
        \TransitiveStage{0}{(a) One copy of each world.}
    \end{minipage}\hfill
    \begin{minipage}[t]{.32\linewidth}\centering
        \TransitiveStage{1}{(b) Saturate $a_0$.}
    \end{minipage}\hfill
    \begin{minipage}[t]{.32\linewidth}\centering
        \TransitiveStage{2}{(c) Saturate $b_0,c_0$.}
    \end{minipage}

    \medskip
    \begin{minipage}[t]{.32\linewidth}\centering
        \TransitiveStage{3}{(d) A completion of (c).}
    \end{minipage}\hfill
    \begin{minipage}[t]{.32\linewidth}\centering
        \TransitiveStage{4}{(e) From (c), add $d_1Rd_1$.}
    \end{minipage}\hfill
    \begin{minipage}[t]{.32\linewidth}\centering
        \TransitiveStage{5}{(f) $c_R(d_1,d)=2>1$.}
    \end{minipage}
\end{figure}

    A different choice after (c) shows why a stage need not have a completion.
    Adding $d_1Rd_1$, as in (e), preserves transitivity and respects every count bound.
    In any completion, $d_1$ needs an $e$-successor.
    Since $b_0Rd_1$ and the saturated point $b_0$ has only $e_0$ as an $e$-successor, transitivity forces $d_1Re_0$.
    Similarly, since $c_0Re_0$ and the saturated point $c_0$ has only $d_0$ as a $d$-successor, transitivity forces $e_0Rd_0$.
    Then $d_1Rd_0$ by transitivity, so $d_1$ has the two distinct $d$-successors $d_0,d_1$, contrary to $S(d,d)=1$.
    These forced edges are shown in (f), which therefore fails the count bound.
\end{example}

To describe the possible next steps, we need to identify which counts still need to be filled and which rules still need to be satisfied.

\begin{definition}[Unmet requirements]
    Let $G=(X,R,\pi)$ be a stage.
    \begin{itemize}
        \item
        A \textit{count requirement} is a pair $(a,u)\in X\times W$.
        It is \textit{unmet} if $c_R(a,u)<S(\pi(a),u)$.
        \item
        Substituting copies for the universal variables of a rule gives a \textit{rule instance}.
        A rule instance is \textit{unmet} if its antecedent is true and its consequent is false in $(X,R)$.
    \end{itemize}
    The stage $G$ is \textit{complete} if it has no unmet requirement, that is, every point is saturated and $(X,R)$ satisfies $\Sigma$.
\end{definition}

Now we try to meet every unmet requirement one by one.
To decide which unmet requirement to address at each step, fix the following order.
Order the worlds as $w_1,\ldots,w_k$ and the rules as $\sigma_1,\ldots,\sigma_m$, and fix an order of the universal variables in each rule.
\begin{itemize}
    \item
    Fix an enumeration $a_0,\ldots,a_{n_0-1}$ of the copies in the initial stage, and give $a_i$ the number $i$.
    If a step adds $r>0$ new copies to a stage with $n$ copies, give them the numbers $n,\ldots,n+r-1$.
    A copy keeps its number at later stages.
    \item
    Assign to each count requirement $(a,u)$ the number of $a$.
    For a rule instance with universal variables, assign the largest number among the substituted copies.
    \item
    Order the requirements by increasing assigned number.
    Among requirements with the same number, place count requirements first, in the order $(a,w_1),\ldots,(a,w_k)$.
    Then place rule instances in order of their rule indices.
    For instances of the same rule, compare the tuples of substituted copy numbers at their first different entry, placing the smaller entry first.
    Rule instances with no universal variables precede all other requirements and are ordered by rule index.
\end{itemize}
Since $W$ and $\Sigma$ are finite, only finitely many requirements involve copies numbered at most $n$, for each $n$.
Hence, every requirement has only finitely many predecessors.
At each step, we address the first unmet requirement.

Let $\Next(G)$ be the set of \textit{next stages} of $G$.
If $G$ is complete, let $\Next(G)=\varnothing$.
Otherwise, consider its first unmet requirement.

\begin{enumerate}
    \item
    For a count requirement $(a,u)$, choose an existing copy $b$ of $u$ with $\neg aRb$, or let $b$ be a new copy of $u$.
    Add the arrow from $a$ to the chosen copy.
    \item
    For a rule instance, choose a disjunct of the consequent and assign copies to its existential variables.
    The assignment may use existing or new copies of any type in $W$ and must satisfy the equalities and inequalities in the chosen conjunction.
    Add the edges in that conjunction.
\end{enumerate}

For each choice, let $Y$ consist of $X$ and the new copies used in that choice.
Extend $\pi$ to $\pi':Y\to W$ by mapping each new copy to the world it copies.
Let $F$ consist of the edges of $R$ together with the chosen edges.
If $\cl_Y(F)$ exists and $(Y,\cl_Y(F),\pi')$ is a stage, include this triple in $\Next(G)$.

Note that $\Next(G)$ is finite and can be computed from $G$.
A disjunct with $k$ existential variables uses at most $k$ new copies, whose types are chosen from $W$ and whose numbers follow those already assigned in $X$.
Since $X$, $W$, and $\Sigma$ are finite, there are only finitely many choices to check.

Moreover, each next stage keeps all existing copies and edges and adds at least one copy or edge.
For a count deficit, we add a new edge.
For an unmet rule instance, we must add a point or an edge to make its consequent true.

Now we check that our construction does not miss any possible completion.
The following lemma shows that every completion of a stage remains a completion of at least one of its next stages.

\begin{lemma}\label{lem:compatible-stage}
    If $G$ has an unmet requirement, every completion of $G$ extends some $G'\in\Next(G)$ after renaming the new copies of $G'$.
\end{lemma}

\begin{proof}
    Let $G=(X,R,\pi)$ and let $(Z,T,\rho)$ be a completion of $G$.
    Consider the first unmet requirement of $G$.
    \begin{itemize}
        \item
        Suppose it is a count requirement $(a,u)$.
        Since $|R(a)\cap X_u|<S(\pi(a),u)=|T(a)\cap\rho^{-1}[\{u\}]|$, there is $b\in T(a)\cap\rho^{-1}[\{u\}]$ with $\neg aRb$.
        Choose $b$ as the additional successor.

        \item
        Suppose it is a rule instance with universal variables assigned the tuple $\bar a$.
        Its antecedent holds in $(X,R)$ and therefore in $(Z,T)$.
        Since $(Z,T)\models\Sigma$, choose a disjunct $B_i$ and a tuple $\bar b$ in $Z$ such that $(Z,T)\models B_i(\bar a,\bar b)$.
        Use these points as witnesses and add the edges specified by $B_i$.
    \end{itemize}

    Let $Y$ consist of $X$ and the chosen points, let $\pi'=\rho\upharpoonright Y$, and let $F$ be $R$ together with the chosen edges.
    Then $F\subseteq T\cap(Y\times Y)$.
    Since $\PP$ consists of universal rules, $(Y,T\cap(Y\times Y))\models\PP$.
    Hence, $R':=\cl_Y(F)$ exists and $R'\subseteq T\cap(Y\times Y)$.

    For every $a\in Y$ and $u\in W$, we have
    $$|R'(a)\cap(\pi')^{-1}[\{u\}]|\le|T(a)\cap\rho^{-1}[\{u\}]|=S(\pi'(a),u).$$
    Moreover, $\pi'$ is onto because it extends $\pi$.
    Thus, $(Y,R',\pi')$ is a stage and, after numbering the new copies as prescribed, belongs to $\Next(G)$.
    Since $R'\subseteq T$ and $\pi'=\rho\upharpoonright Y$, the given completion extends this next stage up to those names.
\end{proof}

\subsection{The Search Tree}\label{sec:deciding-realization}

We organize the possible successive choices of next stages into a tree.

\begin{definition}[Search tree]\label{def:search-tree}
    Let $G_0$ be a stage.
    Its \textit{search tree} is defined as follows.
    \begin{itemize}
        \item
        A \textit{node} is a finite sequence $(G_0,\ldots,G_n)$ such that $G_{i+1}\in\Next(G_i)$ for $0\le i<n$.
        The root is the one-term sequence $(G_0)$, and a node $(G_0,\ldots,G_n)$ is at \textit{level} $n$.
        \item
        The \textit{children} of $(G_0,\ldots,G_n)$ are the sequences $(G_0,\ldots,G_n,G_{n+1})$ with $G_{n+1}\in\Next(G_n)$.
        \item
        An \textit{infinite branch} is a sequence $G_0,G_1,\ldots$ such that each finite initial segment $(G_0,\ldots,G_n)$ is a node.
    \end{itemize}
\end{definition}

Each node has finitely many children, since $\Next(G)$ is finite for every stage $G$.
Let $\G_n$ be the set of last stages of the nodes at level $n$.
We have
$$\G_0=\{G_0\}\text{\ \ and\ \ }\G_{n+1}=\bigcup_{G\in\G_n}\Next(G).$$
Thus, each level is finite and can be computed from the preceding one.

\begin{theorem}[Exact realization by stages]\label{thm:effective-realization}
    Let $G_0$ be a stage and consider its search tree.
    A completion of $G_0$ exists iff some node ends in a complete stage or the tree has an infinite branch, and the union of the stages along any infinite branch is a countably infinite, image-finite completion of $G_0$.
    In particular, a finite completion exists iff some node ends in a complete stage.
\end{theorem}

\begin{proof}
    $(\Rightarrow)$
    Let $(Z,T,\rho)$ be a completion of $G_0$.
    By Lemma~\ref{lem:compatible-stage}, we can successively choose stages $G_n=(X_n,R_n,\pi_n)$ such that $G_{n+1}\in\Next(G_n)$ and, after renaming the new copies, $X_n\subseteq Z$, $R_n\subseteq T$, and $\pi_n=\rho\upharpoonright X_n$.
    The construction either reaches a complete stage or continues along an infinite branch.
    If $Z$ is finite, $|X_n|+|R_n|$ strictly increases and is bounded by $|Z|+|T|$.
    Hence, a complete stage is reached after finitely many steps.

    $(\Leftarrow)$
    A complete stage at any node is a finite completion of $G_0$.

    Suppose $G_0,G_1,\ldots$ is an infinite branch, with $G_n=(X_n,R_n,\pi_n)$.
    Let $X=\bigcup_n X_n$, $R=\bigcup_n R_n$, and $\pi=\bigcup_n\pi_n$.
    For $u\in W$, let $X_u:=\pi^{-1}[\{u\}]$.

    Every unmet requirement is eventually met.
    Indeed, each rule instance is selected at most once, since its witnesses remain.
    Each count requirement $(a,u)$ is selected at most $S(\pi(a),u)$ times, since each selection increases its count by at least $1$.
    If a requirement stayed unmet, all later selections would be restricted to it and its finitely many predecessors.
    Only finitely many such selections are possible, contrary to the infinite branch.
    We claim that $(X,R,\pi)$ is a countably infinite, image-finite completion of $G_0$.

    \begin{itemize}
        \item
        Let $a\in X$ and $u\in W$, and choose $n_0$ with $a\in X_{n_0}$.
        The sets $R_n(a)\cap X_u$ increase with $n$, and their sizes never exceed $S(\pi(a),u)$.
        Since the count requirement is eventually met, we have $|R(a)\cap X_u|=\sup_{n\ge n_0}c_{R_n}(a,u)=S(\pi(a),u)$.

        \item
        Suppose $(X,R)\models A(\bar a)$ for an instance of a rule in $\Sigma$.
        Since $A$ is a finite conjunction of relation formulas, equalities, and inequalities, there is $n$ with $\bar a$ in $X_n$ and $(X_n,R_n)\models A(\bar a)$.
        The rule instance is already met or is eventually met.
        Hence, there are some $j\ge n$, some disjunct $B_i$ and some $\bar b$ in $X_j$ such that $(X_j,R_j)\models B_i(\bar a,\bar b)$.
        The conjunction $B_i(\bar a,\bar b)$ remains true in $(X,R)$.
        Thus, $(X,R)\models\Sigma$.

        \item
        The map $\pi$ is onto because it extends $\pi_0$.
        The set $X$ is countable as a union of finite sets.
        If $X$ were finite, the strictly increasing sequence $|X_n|+|R_n|$ would be bounded by $|X|+|X|^2$, a contradiction.
        Thus, $X$ is countably infinite.
        Finally, $|R(a)|=\sum_{u\in W}S(\pi(a),u)<\aleph_0$ for every $a\in X$.
    \end{itemize}
    Therefore, $(X,R,\pi)$ is a countably infinite, image-finite completion of $G_0$.
\end{proof}

\begin{corollary}[Effective search]\label{cor:realization-search}
    Let $G_0$ be a stage.
    \begin{enumerate}
        \item
        Given $m\in\mathbb N$, it is decidable whether $G_0$ has a completion $(Z,T,\rho)$ with $|Z|\le m$.
        \item
        Searching successive levels of the search tree has the following outcomes.
        \begin{enumerate}
            \item
            It returns a finite completion iff one exists.
            \item
            It reports that no completion exists iff there is none.
            \item
            It continues indefinitely iff completions exist but every completion is infinite.
        \end{enumerate}
    \end{enumerate}
\end{corollary}

\begin{proof}
    \begin{enumerate}
        \item
        By the proof of Theorem~\ref{thm:effective-realization}, a finite completion can be followed to a complete stage using only its own copies.
        Hence, a completion on at most $m$ copies exists iff a complete stage can be reached using at most $m$ copies.
        This search is finite, since each stage has finitely many next stages and each step increases $|X|+|R|\le m+m^2$.

        \item
        Compute $\G_0,\G_1,\ldots$ in order.
        If some stage in $\G_n$ is complete, return it.
        If $\G_n=\varnothing$, stop and report that no completion exists.
        Theorem~\ref{thm:effective-realization} ensures that a finite completion is found if one exists.
        If no completion exists, the tree has no infinite branch and is finite by K\"onig's lemma, so $\G_n=\varnothing$ for some $n$.
        In the remaining case, the tree has an infinite branch and no complete stage, so the search continues indefinitely.
        \qedhere
    \end{enumerate}
\end{proof}

To search for an exact realization of $(W,S)$ satisfying $\Sigma$, let $X_0=\{x_0\mid x\in W\}$ and define $\pi_0(x_0)=x$.
If $\cl_{X_0}(\varnothing)$ exists and $G_0=(X_0,\cl_{X_0}(\varnothing),\pi_0)$ is a stage, use $G_0$ as the initial stage.
Otherwise, no such realization exists.

We show that every exact realization satisfying $\Sigma$ can indeed serve as a completion of $G_0$.
Given such a realization, choose one copy of each world $x$ and name it $x_0$.
The relation restricted to these copies satisfies $\PP$, since its rules are universal.
Hence, $\cl_{X_0}(\varnothing)$ exists and is contained in this restricted relation.
Its counts therefore do not exceed those in the given realization.
Thus, $G_0$ is a stage and the given realization extends it.\footnote{I built the \href{https://kripke-exact-realization.hloosvheera.chatgpt.site}{online matrix realizer} with Codex. Readers are welcome to try it with their own matrices and frame conditions.}

\subsection{Examples of Exact Realization}

A relation $R$ on $W$ is \textit{confluent} if $xRy\wedge xRz\Rightarrow\exists u\in W\,(yRu\wedge zRu)$ for all $x,y,z\in W$.
For the last two rows of Table~\ref{tab:exact}, assume (R) and (T), so that $R_S$ is reflexive and transitive.
Order the clusters of $R_S$ as in Definition~\ref{def:cluster}.
For $x\in W$ and a cluster $C$, let $k_{x,C}\in\mathbb N$ satisfy $S(x,u)=k_{x,C}S(u,u)$ for every $u\in C$, if such a number exists.

\begin{table}[!htb]
    \centering
    \begin{tabular}{@{}ll@{}}
        \toprule
        Property & Condition on $S$ \\
        \midrule
        Serial &
            (S)\enspace$\exists u\,(S(x,u)>0)$ \\
        Reflexive &
            (R)\enspace $S(x,x)>0$ \\
        Irreflexive &
            Any $S$ \\
        Symmetric &
            $xR_Sy\Rightarrow yR_Sx$ \\
        Antisymmetric &
            Any $S$ \\
        Transitive &
            (T)\enspace $xR_Sy\Rightarrow S(y,u)\le S(x,u)$ \\
        Euclidean &
            $xR_Sy\Rightarrow S(x,u)\le S(y,u)$ \\
        Functional &
            $\sum_{u\in W}S(x,u)\le1$ \\
        Confluent &
            $R_S$ is confluent \\
        Transitive + Euclidean &
            $xR_Sy\Rightarrow S(x,u)=S(y,u)$ \\
        Serial + Transitive + Euclidean &
            (S) and $xR_Sy\Rightarrow S(x,u)=S(y,u)$ \\
        Equivalence Relation &
            (R) and $xR_Sy\Rightarrow S(x,u)=S(y,u)$ \\
        \midrule
        Reflexive + Transitive &
            (R), (T), and (K)\enspace $k_{x,C}$ exists for all $x\in W$ and every $R_S$-cluster $C$ \\
        Reflexive + Transitive + Confluent &
            (R), (T), (K), and $\sum_{C\text{ is maximal}}k_{x,C}=1$ \\
        \bottomrule
    \end{tabular}
    \caption{Conditions for exact realization. All free world variables are universally quantified over $W$.}\label{tab:exact}
\end{table}
\FloatBarrier

\begin{proposition}[Exact frame conditions]\label{prop:exact-properties}
    Let $(W,S)$ be a finite weighted frame.
    An exact realization with a given property exists iff the condition in Table~\ref{tab:exact} holds.
\end{proposition}

The proof is in Appendix~\ref{app:exact-frame-conditions}.

\begin{example}[Finite symmetry realization]\label{ex:symmetric-saturation}
    Let $S=\left(\begin{smallmatrix}2&2&2\\1&0&0\\3&0&2\end{smallmatrix}\right)$ on $x,y,z$ in this order.
    In (a), we give $x_0$ two successors of each type.
    In (b), we fill the rows at $z_0,z_1$, and in (c), those at $x_1,x_2$.
    Each edge is added in both directions.
    All copies are saturated in (c), so the construction is complete.

    \par\smallskip
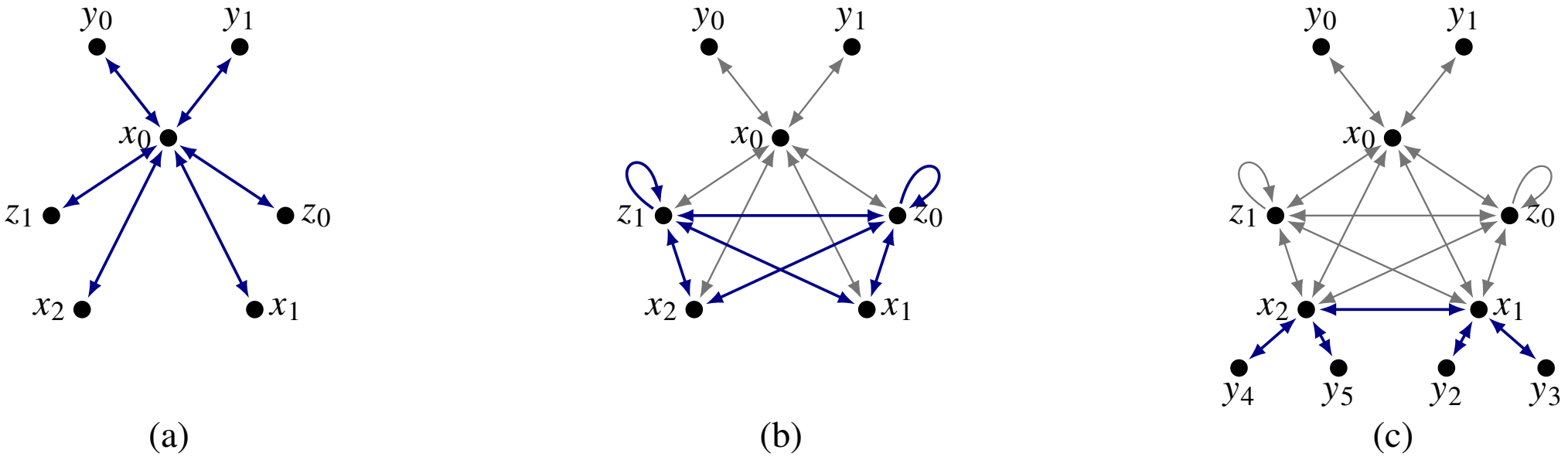
\begingroup
    \centering
    \newcommand{\SymmetricStage}[2]{%
        \begin{tikzpicture}[
            x=.71cm,y=.82cm,
            p/.style={circle,fill,inner sep=1.5pt},
            pair/.style={{Latex[length=1.5mm]}-{Latex[length=1.5mm]},shorten <=.7pt,shorten >=.7pt},
            a/.style={-{Latex[length=1.5mm]},shorten <=.7pt,shorten >=.7pt},
            old/.style={black!54,line width=.44pt},
            fresh/.style={blue!53!black,line width=.69pt},
            first/.style={old},second/.style={old},
            every label/.style={font=\footnotesize,inner sep=1.2pt}
        ]
            \useasboundingbox (-2.9,-1.55) rectangle (2.9,2.6);
            \node[p,label=left:$x_0$] (x0) at (0,1.2) {};
            \node[p,label=above:$y_0$] (y0) at (-.86,2.15) {};
            \node[p,label=right:$z_0$] (z0) at (1.41,.39) {};
            \ifnum#1>0
                \ifnum#1=1 \tikzset{first/.style={fresh}} \fi
                \node[p,label=right:$x_1$] (x1) at (1.04,-.59) {};
                \node[p,label=left:$x_2$] (x2) at (-1.04,-.59) {};
                \node[p,label=above:$y_1$] (y1) at (.86,2.15) {};
                \node[p,label=left:$z_1$] (z1) at (-1.41,.39) {};
                \foreach \target in {x1,x2,y0,y1,z0,z1} \draw[pair,first] (x0) -- (\target);
            \fi
            \ifnum#1>1
                \ifnum#1=2 \tikzset{second/.style={fresh}} \fi
                \foreach \source in {z0,z1}
                    \foreach \target in {x1,x2} \draw[pair,second] (\source) -- (\target);
                \draw[pair,second] (z0) -- (z1);
                \draw[a,second] (z0) edge[loop,out=75,in=33,min distance=6mm,looseness=9] (z0);
                \draw[a,second] (z1) edge[loop,out=146,in=103,min distance=6mm,looseness=9] (z1);
            \fi
            \ifnum#1>2
                \node[p,label=below:$y_2$] (y2) at (.65,-1.20) {};
                \node[p,label=below:$y_3$] (y3) at (1.85,-1.20) {};
                \node[p,label=below:$y_4$] (y4) at (-1.85,-1.20) {};
                \node[p,label=below:$y_5$] (y5) at (-.65,-1.20) {};
                \draw[pair,fresh] (x1) -- (x2);
                \foreach \target in {y2,y3} \draw[pair,fresh] (x1) -- (\target);
                \foreach \target in {y4,y5} \draw[pair,fresh] (x2) -- (\target);
            \fi
        \end{tikzpicture}\par
        {\footnotesize #2\par}%
    }
    \noindent
    \begin{minipage}[t]{.32\linewidth}
        \centering
        \SymmetricStage{1}{(a)}
    \end{minipage}\hfill
    \begin{minipage}[t]{.32\linewidth}
        \centering
        \SymmetricStage{2}{(b)}
    \end{minipage}\hfill
    \begin{minipage}[t]{.32\linewidth}
        \centering
        \SymmetricStage{3}{(c)}
    \end{minipage}\par
\endgroup

    The realization in (c) uses six copies of $y$, and every finite symmetric exact realization needs at least this many.
    To see this, let $n_t=|X_t|$ for each $t\in W$.
    Each $x$-copy sees two $y$-copies, while each $y$-copy sees one $x$-copy, so symmetry requires $2n_x=n_y$.
    Similarly, counting the edges between $X_x$ and $X_z$ gives $2n_x=3n_z$.
    Hence, $3\mid n_x$ and $n_x>0$, so $n_y=2n_x\ge6$.
\end{example}

Symmetry alone can require infinitely many copies in an exact realization.
For the other frame classes in Table~\ref{tab:exact}, a finite exact realization exists whenever an exact realization exists.
The following example shows why symmetry requires separate treatment.

\Needspace{20\baselineskip}
\begin{example}[Infinite symmetric realization]\label{ex:infinite-symmetric-realization}
    Let $S=\left(\begin{smallmatrix}0&1&1\\1&0&1\\2&1&0\end{smallmatrix}\right)$ on $x,y,z$ in this order.
    In a finite symmetric exact realization, let $n_t=|X_t|$.
    Counting edges between each pair of types from both ends gives $n_x=n_y=n_z$ and $n_x=2n_z$, contrary to $n_x>0$.

    For a countable realization, use copies $x_n,y_n,z_n$ for $n\in\mathbb N$ with the following successor sets.
    \par\smallskip
    \noindent
    \begin{minipage}[c]{.44\linewidth}
        \centering
        $\begin{aligned}
            R(x_n)&=\{y_n,z_{\lfloor n/2\rfloor}\},\\
            R(y_n)&=\{x_n,z_n\},\\
            R(z_n)&=\{x_{2n},x_{2n+1},y_n\}.
        \end{aligned}$
    \end{minipage}\hfill
    \begin{minipage}[c]{.52\linewidth}
        \centering
        \begin{tikzpicture}[
    x=.74cm,y=.72cm,
    point/.style={circle,fill,inner sep=1.1pt},
    both/.style={{Latex[length=1.1mm]}-{Latex[length=1.1mm]},line width=.35pt,shorten <=.45pt,shorten >=.45pt},
    continuation/.style={densely dashed,black!50,line width=.35pt},
    every label/.style={font=\scriptsize,inner sep=1pt}
]
    \node[point,label=below:$x_0$] (x0) at (-1.10,0) {};
    \node[point,label=above:$y_0$] (y0) at (-.55,.85) {};
    \node[point,label=below:$z_0$] (z0) at (0,0) {};
    \node[point,label=below:$x_1$] (x1) at (1,0) {};
    \node[point,label=below:$y_1$] (y1) at (2,0) {};
    \node[point,label=above:$z_1$] (z1) at (3,0) {};

    \node[point,label=above:$x_2$] (x2) at (4.10,1) {};
    \node[point,label=above:$y_2$] (y2) at (5.15,1) {};
    \node[point,label=above:$z_2$] (z2) at (6.20,1) {};
    \node[point,label=below:$x_3$] (x3) at (4.10,-1) {};
    \node[point,label=below:$y_3$] (y3) at (5.15,-1) {};
    \node[point,label=below:$z_3$] (z3) at (6.20,-1) {};

    \node[point,label=above:$x_4$] (x4) at (7.35,1.62) {};
    \node[point,label=below:$x_5$] (x5) at (7.35,.38) {};
    \node[point,label=above:$x_6$] (x6) at (7.35,-.38) {};
    \node[point,label=below:$x_7$] (x7) at (7.35,-1.62) {};

    \foreach \source/\target in {%
        x0/y0,y0/z0,z0/x0,z0/x1,x1/y1,y1/z1,%
        z1/x2,x2/y2,y2/z2,z1/x3,x3/y3,y3/z3,%
        z2/x4,z2/x5,z3/x6,z3/x7%
    } {
        \draw[both] (\source) -- (\target);
    }
    \foreach \source in {x4,x5,x6,x7} {
        \draw[continuation] (\source) -- ++(.45,0) node[right,font=\scriptsize,inner sep=1pt] {$\cdots$};
    }
\end{tikzpicture}
    \end{minipage}\par\smallskip
    The counts agree with $S$.
    The edges between $x$- and $z$-copies are symmetric since $\lfloor n/2\rfloor=m$ iff $n\in\{2m,2m+1\}$, and the other edges come in opposite pairs.
    Hence, the search for a symmetric exact realization continues indefinitely by Corollary~\ref{cor:realization-search}(2).
\end{example}

A weighted frame may validate all the axioms for a class of Kripke frames and still have no exact realization in that class.
The following example shows this for both transitive and Euclidean frames.

\begin{example}[Countermodels]\label{ex:incompatible-counts}
    Let $S=\left(\begin{smallmatrix}0&1&1\\0&4&2\\0&2&1\end{smallmatrix}\right)$ on $x,y,z$ in this order.

    
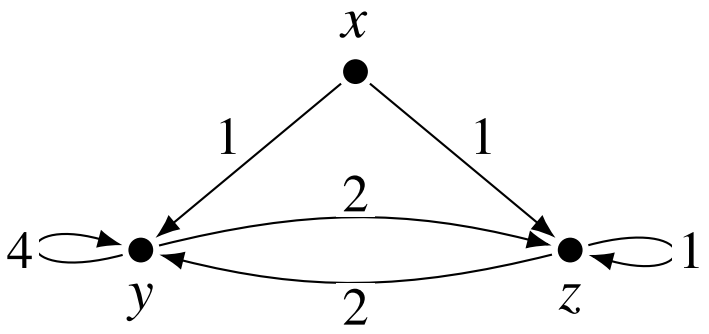
\begin{center}
    \begin{tikzpicture}[
    point/.style={circle,fill,inner sep=1.65pt},
    arrow/.style={-{Latex[length=1.65mm]},shorten <=1pt,shorten >=1pt},
    weight/.style={font=\small,inner sep=1.1pt,fill=white}
]
    \node[point,label=above:$x$] (x) at (0,1.18) {};
    \node[point,label=below:$y$] (y) at (-1.42,0) {};
    \node[point,label=below:$z$] (z) at (1.42,0) {};
    \draw[arrow] (x) -- node[weight,above left] {$1$} (y);
    \draw[arrow] (x) -- node[weight,above right] {$1$} (z);
    \draw[arrow] (y) to[bend left=14] node[weight,above] {$2$} (z);
    \draw[arrow] (z) to[bend left=14] node[weight,below] {$2$} (y);
    \path[arrow] (y) edge[loop left,min distance=8mm,looseness=10] node[weight,left] {$4$} (y)
                 (z) edge[loop right,min distance=8mm,looseness=10] node[weight,right] {$1$} (z);
\end{tikzpicture}
    \end{center}

    The support is transitive and Euclidean, and $\succeq_y=\succeq_z$ since the row at $y$ is twice the row at $z$.
    Thus, $\CA$ and $\GS$ hold by Proposition~\ref{prop:weighted-axioms}(3) and (4).
    The transitive inequality fails at $xR_Sy$, since $S(y,y)>S(x,y)$.
    The Euclidean inequality fails at $yR_Sz$, since $S(y,y)>S(z,y)$.
    Hence, neither exact realization exists.
\end{example}

Several frame properties may each admit an exact realization while admitting none together.
The following example shows how their requirements can conflict, and how changing a weight can resolve the conflict while preserving every comparison.

\begin{example}\label{ex:joint-exact}
    Let $S=\left(\begin{smallmatrix}1&3\\0&2\end{smallmatrix}\right)$ on $x,y$ in this order.
    (a) and (b) show a transitive exact realization and a reflexive one, respectively.

    Suppose that an exact realization were both reflexive and transitive.
    Every $y$-copy $y_i$ would have $R(y_i)=\{y_i,y_j\}$ for some $j\ne i$.
    By transitivity, $R(y_j)\subseteq R(y_i)$.
    Since $y_j$ also has exactly two successors, $R(y_j)=\{y_i,y_j\}$.
    Thus, the $y$-copies would be partitioned into disjoint pairs.
    If an $x$-copy saw either member of a pair, transitivity would force it to see both.
    Its number of $y$-successors would therefore be even, contrary to $S(x,y)=3$.

    \par\smallskip
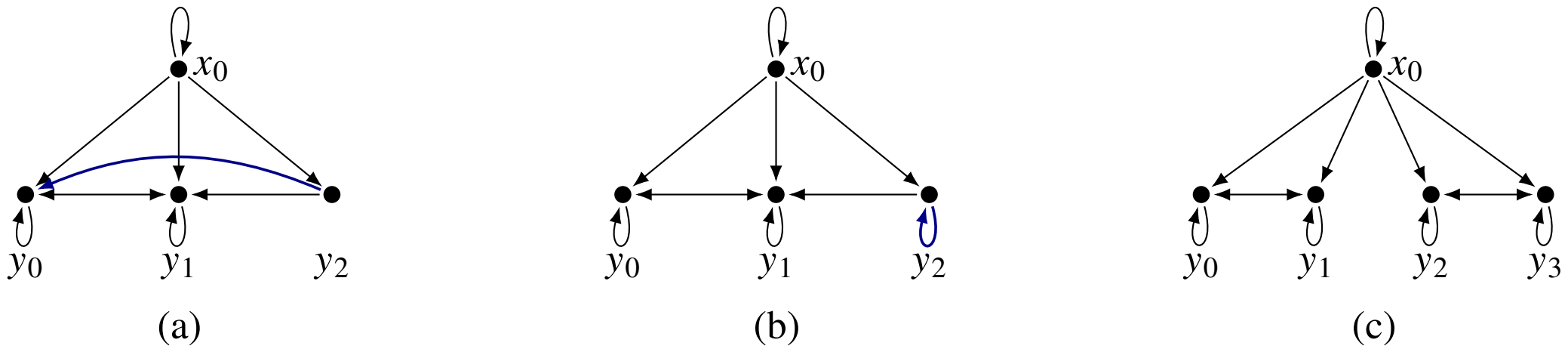
\begingroup
    \centering
    \newcommand{\JointFrame}[2]{%
        \begin{tikzpicture}[
            x=.79cm,y=.82cm,
            p/.style={circle,fill,inner sep=1.5pt},
            a/.style={-{Latex[length=1.45mm]},shorten <=.75pt,shorten >=.75pt},
            both/.style={{Latex[length=1.45mm]}-{Latex[length=1.45mm]},shorten <=.75pt,shorten >=.75pt},
            change/.style={blue!53!black,line width=.68pt},
            every label/.style={font=\small,inner sep=1.3pt}
        ]
            \useasboundingbox (-2.26,-.94) rectangle (2.26,2.10);
            \node[p,label=right:$x_0$] (x) at (0,1.42) {};
            \draw[a] (x) edge[loop above,min distance=6mm,looseness=8] (x);
            \ifnum#1<2
                \node[p] (y0) at (-1.7,.08) {};
                \node[font=\small] at (-1.7,-.69) {$y_0$};
                \node[p] (y1) at (0,.08) {};
                \node[font=\small] at (0,-.69) {$y_1$};
                \node[p] (y2) at (1.7,.08) {};
                \node[font=\small] at (1.7,-.69) {$y_2$};
                \foreach \target in {y0,y1,y2} \draw[a] (x) -- (\target);
                \draw[both] (y0) -- (y1);
                \draw[a] (y2) -- (y1);
                \foreach \target in {y0,y1} \draw[a] (\target) edge[loop below,min distance=4.8mm,looseness=8] (\target);
                \ifnum#1=0
                    \draw[a,change] (y2) to[bend right=23] (y0);
                \else
                    \draw[a,change] (y2) edge[loop below,min distance=4.8mm,looseness=8] (y2);
                \fi
            \else
                \foreach \idx/\pos in {0/-1.91,1/-.64,2/.64,3/1.91} {
                    \node[p] (y\idx) at (\pos,.08) {};
                    \node[font=\small] at (\pos,-.69) {$y_{\idx}$};
                    \draw[a] (x) -- (y\idx);
                    \draw[a] (y\idx) edge[loop below,min distance=4.7mm,looseness=8] (y\idx);
                }
                \draw[both] (y0) -- (y1);
                \draw[both] (y2) -- (y3);
            \fi
        \end{tikzpicture}\par
        {\small #2\par}%
    }
    \noindent
    \begin{minipage}[t]{.32\linewidth}\centering
        \JointFrame{0}{(a)}
    \end{minipage}\hfill
    \begin{minipage}[t]{.32\linewidth}\centering
        \JointFrame{1}{(b)}
    \end{minipage}\hfill
    \begin{minipage}[t]{.32\linewidth}\centering
        \JointFrame{2}{(c)}
    \end{minipage}\par
\endgroup

    Changing $S(x,y)$ to $4$ allows an $x$-copy to see two whole pairs, as in (c).
    This change preserves the order $\{x,y\}\succ_x\{y\}\succ_x\{x\}\succ_x\varnothing$ and hence every comparison at $x$.
\end{example}

\subsection{Changing Weights}\label{sec:row-equivalence}

Example~\ref{ex:joint-exact} shows that we can change weights while preserving all comparisons between subsets of $W$.
We now study such changes and show that they preserve the truth of every formula under every valuation.

\begin{lemma}[Truth in an exact realization]\label{lem:copy-realization}
    Let $(X,R,\pi)$ be an exact realization of $(W,S)$ and let $V^*(p)=\pi^{-1}[V(p)]$.
    Then, for every $a\in X$ and $\varphi\in\Lang_\#$,
    $$(X,R,V^*),a\models\varphi\iff(W,S,V),\pi(a)\models\varphi.$$
\end{lemma}

\begin{proof}
    By exactness, $|R(a)\cap\pi^{-1}[A]|=\sum_{u\in A}S(\pi(a),u)=s_{\pi(a)}(A)$ for every $A\subseteq W$.
    The result follows by induction on $\varphi$, using this identity in the comparison case.
\end{proof}

We also try to preserve the truth of formulas when weights change.
For this, it is enough that each row compares every pair of subsets of $W$ in the same way as before.
We call such rows \textit{equivalent rows}.

\begin{definition}[Equivalent rows]\label{def:row-equivalence}
    The rows at $x$ in two matrices $S$ and $S'$ on $W$ are \textit{equivalent} if $s_x(A)\ge s_x(B)$ iff $s'_x(A)\ge s'_x(B)$ for every $A,B\subseteq W$, where $s'_x(A)=\sum_{u\in A}S'(x,u)$.
\end{definition}

Note that equivalent rows have the same support, since $S(x,u)>0$ iff $\{u\}\succ_x\varnothing$.
Moreover, it is clear that replacing each row by an equivalent row preserves truth under every valuation.
This follows by induction on formulas.
The Boolean cases use the same valuation, and the comparison case follows because the corresponding truth sets agree by induction and the rows compare them in the same way.

The following two operations will suffice for our construction, although there may be other ways to obtain equivalent rows.
\begin{itemize}
    \item
    Multiply a row by a positive integer $k$.
    \item
    Choose $c\in C$ and replace each row in $C$ by $S(c,-)$ for a nonempty $C\subseteq W$ where $\succeq_x=\succeq_y$ for all $x,y\in C$.
\end{itemize}

The following example shows how to change a matrix step by step, preserving all comparisons, until it has a transitive exact realization.

\begin{example}[Changing the rows]\label{ex:row-change}
    Let $S$ be the matrix from Example~\ref{ex:incompatible-counts}, with rows and columns in the order $x,y,z$.
    Note that $\succeq_y=\succeq_z$.
    First replace the row at $y$ by the row at $z$, obtaining $S_1$ with $S_1(y,-)=S_1(z,-)=(0,2,1)$.
    Next multiply the row at $x$ by $2$, obtaining $S_2$ with $S_2(x,-)=(0,2,2)$.
    The rows now satisfy $aR_{S_2}b\Rightarrow S_2(b,u)\le S_2(a,u)$ for all $a,b,u\in W$.
    Hence, $S_2$ has an exact transitive realization, shown on the right in Figure~\ref{fig:row-change}.
    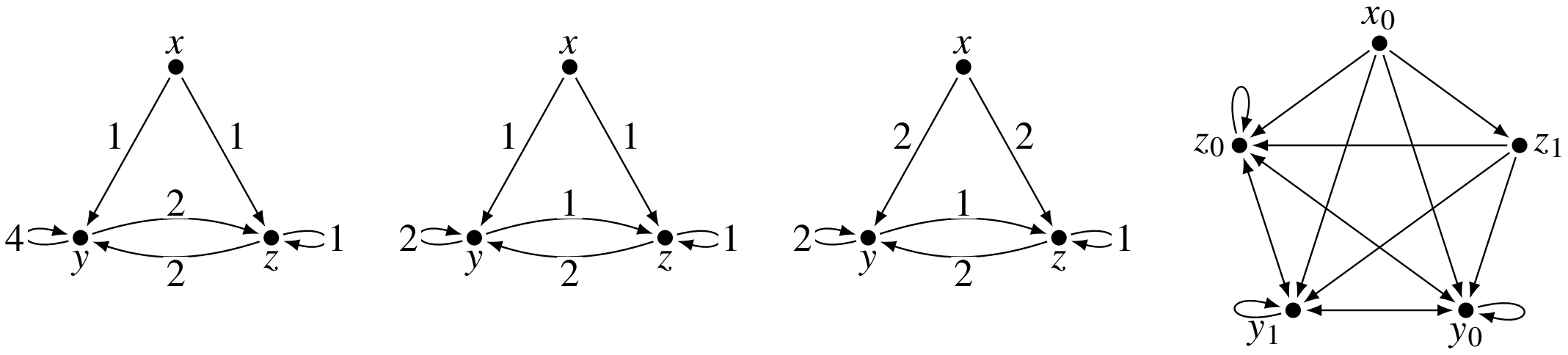
\begin{figure}[H]
    \centering
    \begin{tikzpicture}[
        p/.style={circle,fill,inner sep=1.4pt},
        a/.style={-{Latex[length=1.45mm]},shorten <=1pt,shorten >=1pt,line width=.45pt},
        both/.style={{Latex[length=1.45mm]}-{Latex[length=1.45mm]},shorten <=1pt,shorten >=1pt,line width=.45pt},
        n/.style={font=\small,fill=white,inner sep=.7pt},
        every label/.style={font=\small,inner sep=1pt}
    ]
        \node[font=\small] (S) at (0,2.4) {$S=\begin{pmatrix}0&1&1\\0&4&2\\0&2&1\end{pmatrix}$};
        \node[font=\small] (S1) at (3.55,2.4) {$S_1=\begin{pmatrix}0&1&1\\0&2&1\\0&2&1\end{pmatrix}$};
        \node[font=\small] (S2) at (7.1,2.4) {$S_2=\begin{pmatrix}0&2&2\\0&2&1\\0&2&1\end{pmatrix}$};
        \node (R) at (10.85,2.4) {$(X,R)$};
        \draw[a] (S) -- (S1);
        \draw[a] (S1) -- (S2);
        \draw[a] (S2) -- (R);

        \foreach \center/\weight/\yy/\yz in {0/1/4/2,3.55/1/2/1,7.1/2/2/1} {
            \begin{scope}[shift={(\center,0)}]
                \node[p,label=above:$x$] (x) at (0,1.12) {};
                \node[p,label=below:$y$] (y) at (-.86,-.42) {};
                \node[p,label=below:$z$] (z) at (.86,-.42) {};
                \draw[a] (x) -- node[n,above left] {$\weight$} (y);
                \draw[a] (x) -- node[n,above right] {$\weight$} (z);
                \draw[a] (y) to[bend left=18] node[n,above] {$\yz$} (z);
                \draw[a] (z) to[bend left=18] node[n,below] {$2$} (y);
                \draw[a] (y) edge[loop left,min distance=5.5mm,looseness=8] node[n,left] {$\yy$} (y);
                \draw[a] (z) edge[loop right,min distance=5.5mm,looseness=8] node[n,right] {$1$} (z);
            \end{scope}
        }

        \begin{scope}[shift={(10.85,0)},scale=1.18]
            \node[p,label=above:$x_0$] (x) at (0,1.13) {};
            \node[p,label=right:$z_1$] (z1) at (1.07,.35) {};
            \node[p,label=below:$y_0$] (y0) at (.66,-.91) {};
            \node[p,label=below left:$y_1$] (y1) at (-.66,-.91) {};
            \node[p,label=left:$z_0$] (z0) at (-1.07,.35) {};
            \foreach \target in {z1,y0,y1,z0} \draw[a] (x) -- (\target);
            \foreach \target in {y0,y1,z0} \draw[a] (z1) -- (\target);
            \draw[both] (y0) -- (y1);
            \draw[both] (y1) -- (z0);
            \draw[both] (z0) -- (y0);
            \draw[a] (y0) edge[loop right,min distance=5mm,looseness=8] (y0);
            \draw[a] (y1) edge[loop left,min distance=5mm,looseness=8] (y1);
            \draw[a] (z0) edge[loop above,min distance=5mm,looseness=8] (z0);
        \end{scope}
    \end{tikzpicture}
    \caption{Changing weights for a transitive realization.}\label{fig:row-change}
\end{figure}
\end{example}

The next lemma uses the two operations in the example to make rows increase along a relation $L$.
We will apply it with $L=R_S^{-1}$ for transitivity and $L=R_S$ for Euclideanness to obtain the inequalities required for the corresponding exact realizations.

\begin{lemma}[Rescaling rows]\label{lem:rescale}
    Let $(W,S)$ be a weighted frame and let $L\subseteq W\times W$.
    Suppose $xLy\Rightarrow R_S(x)\subseteq R_S(y)$, and mutually $L$-reachable worlds have equivalent rows.
    Then there is a matrix $S'$ with equivalent rows such that $xLy\Rightarrow S'(x,u)\le S'(y,u)$ for every $u\in W$.
\end{lemma}

\begin{proof}
    Let $C_1,\ldots,C_m$ be the classes of mutual $L$-reachability, allowing paths of length zero.
    Order them so that $aLb$, $a\in C_j$, $b\in C_i$, and $j\ne i$ imply $j<i$.

    \begin{itemize}
        \item
        For each $i$, choose $c_i\in C_i$ and define $s_i(u):=S(c_i,u)$.
        By assumption, $s_i$ is equivalent to every row in $C_i$.
        In particular, $R_S(y)=\{u\in W\mid s_i(u)>0\}$ for every $y\in C_i$.

        \item
        Define $S'$ successively on $C_1,\ldots,C_m$.
        At $C_i$, the rows on $C_1,\ldots,C_{i-1}$ have already been defined.
        At $C_i$, let
        $$k_i:=\max\left(\{1\}\cup\left\{\left\lceil\frac{S'(a,u)}{s_i(u)}\right\rceil\mid aLb,\ a\notin C_i,\ b\in C_i,\ u\in W,\ s_i(u)>0\right\}\right),$$
        and define $S'(y,u):=k_i s_i(u)$ for $y\in C_i$.
        Every row used to define $k_i$ belongs to an earlier class and is therefore already defined.
        The new row at each $y\in C_i$ is equivalent to its original row.
    \end{itemize}
    Suppose $xLy$, with $x\in C_j$ and $y\in C_i$.
    If $j=i$, then $S'(x,-)=S'(y,-)$.
    Otherwise, $j<i$.
    For any $u\in W$, if $s_i(u)=0$, then $S(x,u)=0$ by $R_S(x)\subseteq R_S(y)$.
    Since equivalent rows have the same support, $S'(x,u)=S'(y,u)=0$.
    If $s_i(u)>0$, the definition of $k_i$ ensures
    $$S'(x,u)\le k_i s_i(u)=S'(y,u).$$
    Thus, the required inequalities hold.
\end{proof}

\begin{theorem}[Transitive and Euclidean realizations]\label{thm:realization}
    Let $(W,S)$ be a weighted frame.
    \begin{enumerate}
        \item
        There are a finite transitive frame $(X,R)$ and a surjection $\pi:X\to W$ preserving every $\Lang_\#$ formula under every valuation $V$ on $W$, with $V^*(p):=\pi^{-1}[V(p)]$ on $X$, iff $(W,S)\models\{(\4),\GS\}$.
        \item
        There are a finite Euclidean frame $(X,R)$ and a surjection $\pi:X\to W$ preserving every $\Lang_\#$ formula under every valuation $V$ on $W$, with $V^*(p):=\pi^{-1}[V(p)]$ on $X$, iff $(W,S)\models\{(\5),\CA\}$.
    \end{enumerate}
\end{theorem}

\begin{proof}
    $(\Rightarrow)$
    It follows from Proposition~\ref{prop:newsound}, preservation of truth, and surjectivity of $\pi$ directly.

    $(\Leftarrow)$
    By row equivalence and Lemma~\ref{lem:copy-realization}, it suffices to find a matrix $S'$ with equivalent rows and a finite exact realization having the required property.
    \begin{enumerate}
        \item
        By Proposition~\ref{prop:weighted-axioms}, $R_S$ is transitive and rows within each cluster are equivalent.
        Since $yR_Sx\Rightarrow R_S(x)\subseteq R_S(y)$, by Lemma~\ref{lem:rescale} with $L=R_S^{-1}$ we have $xR_Sy\Longrightarrow S'(y,u)\le S'(x,u)$.
        \item
        By Proposition~\ref{prop:weighted-axioms}, $R_S$ is Euclidean.
        For distinct mutually reachable $x,y$, Euclideanness implies $x,y\in R_S(x)=R_S(y)$, so $\CA$ ensures $\succeq_x=\succeq_y$.
        Since $xR_Sy\Rightarrow R_S(x)\subseteq R_S(y)$, by Lemma~\ref{lem:rescale} with $L=R_S$ we have $xR_Sy\Longrightarrow S'(x,u)\le S'(y,u)$.
    \end{enumerate}
    Since equivalent rows have the same support, $R_{S'}=R_S$.
    The construction in Appendix~\ref{app:exact-frame-conditions} therefore gives a finite exact realization of $(W,S')$ with the required property.
\end{proof}

\section{Weighted Countermodels}\label{sec:model}
We now construct finite weighted countermodels for unprovable formulas.
We obtain the worlds and their comparisons from maximal consistent sets, then assign weights that reproduce those comparisons.
The method allows us to choose the successor relation to suit the frame conditions.

\subsection{Filtration}

Fix a system $H$ extending $\Kf$ and a formula $\theta$ with $\not\vdash_H\theta$.
A set $\Gamma\subseteq\Lang_\#$ is \textit{$H$-consistent} if $\not\vdash_H\neg\bigwedge\Gamma_0$ for every finite $\Gamma_0\subseteq\Gamma$.
$\Gamma$ is \textit{maximally $H$-consistent} if $\Gamma$ is $H$-consistent and $\Delta$ is not $H$-consistent for all $\Delta\supsetneq\Gamma$.

\begin{definition}[Canonical model]\label{def:canonical-model}
    The \textit{canonical model} of $H$ is $\M_0=(W_0,R_0,V_0)$, where
    \begin{itemize}
        \item
        $W_0$ is the set of all maximally $H$-consistent sets of $\Lang_\#$.
        \item
        For $x,y\in W_0$, $xR_0y$ iff $\{\varphi\in\Lang_\#\mid\Box\varphi\in x\}\subseteq y$.
        \item
        $V_0(p):=\{x\in W_0\mid p\in x\}$ for every propositional variable $p$.
    \end{itemize}
\end{definition}

By the Lindenbaum lemma, there is $x_0\in W_0$ containing $\neg\theta$.
The relation $R_0$ satisfies the following standard existence lemma \cite[Section~4.2]{BlackburnEtAl2001}.

\begin{lemma}[Existence lemma]\label{lem:canonical-successors}
    For every $x\in W_0$ and $\varphi\in\Lang_\#$, $\Diamond\varphi\in x$ iff there is $y\in W_0$ such that $xR_0y$ and $\varphi\in y$.
    By duality, $\Box\varphi\in x$ iff $\varphi\in y$ for every $y$ where $xR_0y$.
\end{lemma}

However, defining $R_0$ through boxed formulas does not fully capture the comparisons in each maximal consistent set.
Hence, the usual truth lemma need not hold for counting formulas in $\M_0$, and $\M_0$ may not be a countermodel of $\theta$.

We now need to assign weights to represent the required comparisons.
Following \textcite{FuZhao2025}, we first construct a weighted model, and then use the results of Section~\ref{sec:real} to obtain a Kripke model that preserves these comparisons.

Since $W_0$ may be infinite and our weighted models should be finite, we first group together worlds that agree on formulas of bounded depth using only the variables of $\theta$.
To specify this bound, we define the depth of a formula by counting its nested comparisons.

\begin{definition}[Depth]
    We define the depth $d$ of a formula by recursion.
    \begin{itemize}
        \item
        $d(p)=d(\top)=d(\bot)=0$ for all $p\in\mathrm{Prop}$;
        \item
        $d(\neg\varphi)=d(\varphi)$;
        \item
        $d(\varphi\wedge\psi)=\max\{d(\varphi),d(\psi)\}$;
        \item
        $d(\C{\varphi,\psi})=1+\max\{d(\varphi),d(\psi)\}$.
    \end{itemize}
    Note that $d(\Box\varphi)=d(\Diamond\varphi)=1+d(\varphi)$ as usual.
\end{definition}

Let $n=d(\theta)$, and for $k\ge0$ let $S_k$ be the set of formulas of depth at most $k$ whose variables occur in $\theta$.
We need to assign weights so that their sums satisfy the comparisons between sets defined by formulas in $S_n$.
Since these comparisons have depth at most $n+1$, we group canonical points by agreement on $S_{n+1}$.

\begin{definition}[Filtration]
    Define an equivalence relation $\sim$ on $W_0$ by $x\sim y$ iff $x\cap S_{n+1}=y\cap S_{n+1}$.
    Let $[x]$ be the equivalence class of $x$.
    The \textit{filtration} of $\M_0$ through $S_{n+1}$ is $\M_1=(W_1,R_1,V_1)$, where
    \begin{itemize}
        \item
        $W_1:=\{[x]\mid x\in W_0\}$.
        \item
        $XR_1Y$ iff there are $x\in X$ and $y\in Y$ such that $xR_0y$.
        \item
        $V_1(p):=\{[x]\mid p\in x\}$ for each variable $p$ occurring in $\theta$, and $V_1(p):=\varnothing$ for all other variables.
    \end{itemize}
    For $X\in W_1$ and $\varphi\in S_{n+1}$, we write $\varphi\in^* X$ iff $\varphi\in x$ for some $x\in X$.
    Since all members of $X$ agree on $S_{n+1}$, this is equivalent to $\varphi\in x$ for every $x\in X$.
\end{definition}

\begin{lemma}[Finiteness of the filtration]\label{lem:finite-records}
    For each $k$, $S_k$ has finitely many classes under provable equivalence in $H$.
    In particular, $W_1$ is finite.
\end{lemma}

\begin{proof}
    We use the induction on depth from \textcite[Section~3, Propositions~1--2]{FuZhao2024}.
    At depth zero, formulas with the same truth table are provably equivalent by TAUT.
    At the next depth, Necessitation and Invariance let us replace each argument of a comparison by its representative at the preceding depth.
    This leaves a finite list of variables and comparisons, so the same truth-table argument applies.
\end{proof}

\subsection{Representing Comparisons}\label{sec:rep-comparisons}

We will represent the comparisons in each $X\in W_1$ by numbers assigned to sets of worlds.
Only sets defined by formulas in $S_n$ are needed.

\begin{definition}[Events and atoms]\label{def:events}
    For any $\varphi\in S_n$, define $U(\varphi):=\{X\in W_1\mid\varphi\in^* X\}$.
    Let $B_n:=\{U(\varphi)\mid\varphi\in S_n\}$.
    We call $A\subseteq W_1$ an \textit{event} if $A\in B_n$.
    The set $B_n$ forms a finite Boolean algebra under intersection, union, and complement in $W_1$, with
    \begin{itemize}
        \item
        $U(\varphi)\cap U(\psi)=U(\varphi\wedge\psi)$.
        \item
        $U(\varphi)\cup U(\psi)=U(\varphi\vee\psi)$.
        \item
        $W_1\setminus U(\varphi)=U(\neg\varphi)$.
        \item
        The least element is $U(\bot)=\varnothing$, and the greatest element is $U(\top)=W_1$.
    \end{itemize}
    An \textit{atom} is a nonempty event $A$ such that every event contained in $A$ is either $\varnothing$ or $A$.
    Let $\mathcal A$ be the set of atoms.
    For $Y\in W_1$, let $A_Y$ be the unique atom containing $Y$.
\end{definition}

The atoms partition $W_1$, and every event is a union of atoms.
For each $A\in B_n$, choose $\varphi_A\in S_n$ with $U(\varphi_A)=A$, taking $\varphi_{\varnothing}=\bot$.

The classes in $W_1$ are distinguished by formulas in $S_{n+1}$.
However, the events of $B_n$ are defined using only $S_n$.
Hence, an atom of $B_n$ may contain several distinct classes.
The following example shows how two distinct classes in $W_1$ can belong to the same atom of $B_n$.

\begin{example}[The atom $U(p)$]\label{ex:atom-records}
    Let $n=0$, with $p$ the only variable.
    To illustrate the definitions, form $W_1$ by grouping the three worlds of the model in Figure~\ref{fig:atom-example} according to their formulas in $S_1$.
    Let $X_t$ be the class of $t$.
    The formula $p$ distinguishes $c$ from $a,b$, and $\Diamond\neg p$ distinguishes $a$ from $b$.
    Thus, $W_1=\{X_a,X_b,X_c\}$.

    The events defined by depth-zero formulas are $B_0=\{\varnothing,U(p),U(\neg p),W_1\}$.
    Hence, the set $U(p)=\{X_a,X_b\}$ shown on the right is an atom containing two classes.
    \begin{figure}[H]
    \centering
    \begin{tikzpicture}[
        world/.style={circle,fill,inner sep=1.5pt},
        arrow/.style={-{Latex[length=1.6mm]},shorten <=1pt,shorten >=1pt},
        note/.style={font=\small,inner sep=2pt}
    ]
        \node[world,label=below:{$a:\{p\}$}] (a) at (0,0) {};
        \node[world,label=below:{$b:\{p\}$}] (b) at (1.4,0) {};
        \node[world,label=below:{$c:\varnothing$}] (c) at (2.8,0) {};
        \draw[arrow] (a) edge[loop above,min distance=5mm,looseness=8] (a);
        \draw[arrow] (b) edge[loop above,min distance=5mm,looseness=8] (b);
        \draw[arrow] (c) edge[loop above,min distance=5mm,looseness=8] (c);
        \draw[arrow] (b) to[bend left=14] (c);
        \draw[arrow] (c) to[bend left=14] (b);

        \node at (3.85,0) {$\longmapsto$};

        \draw[rounded corners=2pt] (4.7,-.56) rectangle (7.65,.78);
        \node at (6.175,1.1) {$U(p)$};
        \node[world,label=above:{$X_a$}] at (5.4,.12) {};
        \node[world,label=above:{$X_b$}] at (6.95,.12) {};
        \node[note] at (5.4,-.3) {$\neg\Diamond\neg p$};
        \node[note] at (6.95,-.3) {$\Diamond\neg p$};

        \draw[rounded corners=2pt] (8,-.56) rectangle (9.5,.78);
        \node at (8.75,1.1) {$U(\neg p)$};
        \node[world,label=above:{$X_c$}] at (8.75,.12) {};
    \end{tikzpicture}
    \caption{Two classes in the atom $U(p)$.}\label{fig:atom-example}
\end{figure}
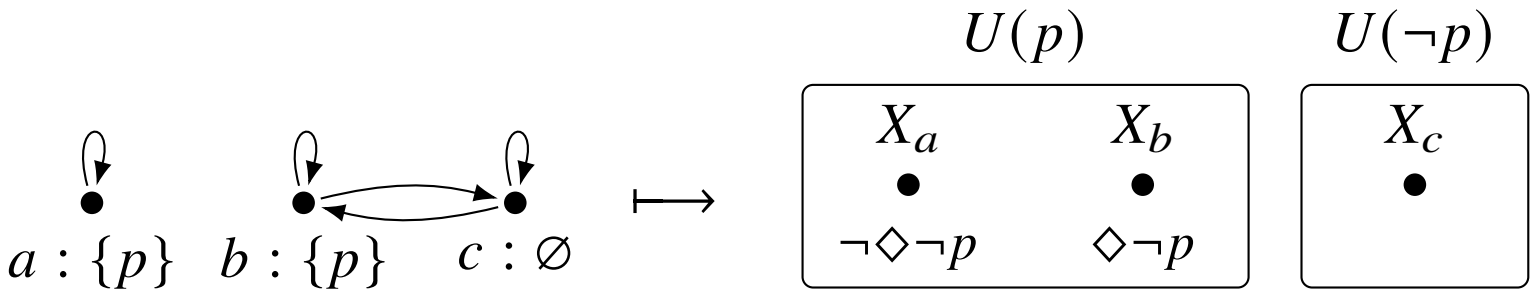
\end{example}

Now we want to represent the comparisons in each $X\in W_1$ by additive weights on events.
To obtain these weights from a representation theorem, we first need a comparison relation on the events.
It is natural to read this relation directly from the comparison formulas in $X$.

\begin{definition}[Comparisons on $X$]\label{def: comparisonsX}
    Define $A\succeq_X B$ iff $(\C{\varphi_A,\varphi_B})\in^* X$.
    Let $\succ_X$ be its strict part.
\end{definition}

Note that $\succeq_X$ is well-defined.
If $U(\varphi)=U(\psi)$, then $\vdash_H\varphi\leftrightarrow\psi$, since $\varphi$ and $\psi$ belong to the same maximally consistent sets.
Hence, by Necessitation and Invariance, $\succeq_X$ is independent of the choice of the formulas $\varphi_A$.

Suppose there is an additive measure $\mu_X:B_n\to\mathbb N$ such that $A\succeq_X B$ iff $\mu_X(A)\ge\mu_X(B)$ for all $A,B\in B_n$.
What must then hold of the comparisons?
By additivity, the weight of an event is the sum of the weights of the atoms it contains.
Thus, when we add the weights of the events in a list, we add an atom's weight once for each event in the list that contains it.

We call two lists $(A_1,\ldots,A_m)$ and $(B_1,\ldots,B_m)$, with $m\ge1$, \textit{balanced} if
$$|\{i\mid C\subseteq A_i\}|=|\{i\mid C\subseteq B_i\}|\text{\ \ \ \ for every $C\in\mathcal A$}.$$
For balanced lists, each atom contributes the same amount to both totals, so $\sum_{i=1}^m\mu_X(A_i)=\sum_{i=1}^m\mu_X(B_i)$.
Hence, if $\mu_X(A_i)\ge\mu_X(B_i)$ for each $i<m$, then $\mu_X(B_m)\ge\mu_X(A_m)$.

For additivity, $\succeq_X$ should satisfy \textit{finite cancellation}, which says whenever the lists are balanced and $A_i\succeq_X B_i$ for every $1\le i<m$, we have $B_m\succeq_X A_m$.
The next lemma uses $\FC_m$ to verify this condition and then applies the representation theorem to obtain additive weights.

\begin{lemma}[Additive representation]\label{lem:measure}
    For every $X\in W_1$, there is a finitely additive measure $\mu_X:B_n\to\mathbb N$ such that, for all $A,B\in B_n$, $A\succeq_X B$ iff $\mu_X(A)\ge\mu_X(B)$.
\end{lemma}

\begin{proof}
    If $\varnothing\succeq_X W_1$, Monotonicity and Comparison Transitivity imply $A\succeq_X B$ for all $A,B\in B_n$, so the zero measure represents $\succeq_X$.

    Otherwise, we use the theorem of Kraft, Pratt, and Seidenberg in the integer-valued form described by \textcite[Theorem~3.7 and the discussion following it]{DingHarrisonTrainorHolliday2020}.
    It suffices to show that $\succeq_X$ is a monotone total preorder satisfying finite cancellation.

    \begin{itemize}
        \item
        \textit{Total Preorder}.
        By Totality and Comparison Transitivity, $\succeq_X$ is a total preorder.

        \item
        \textit{Monotonicity}.
        If $B\subseteq A$, then $\varphi_B\to\varphi_A$ belongs to every $x\in W_0$ and hence is a theorem of $H$.
        By Necessitation and Monotonicity, $A\succeq_X B$.

        \item
        \textit{Finite Cancellation}.
        For each $x\in W_0$, $\varphi_A\in x$ iff $A$ contains the atom of $[x]$.
        Thus, for balanced lists, equally many representatives from each list belong to each $x\in W_0$, so their balance formula is a theorem of $H$.
        By Necessitation and $\FC_m$, $\succeq_X$ satisfies finite cancellation.
        \qedhere
    \end{itemize}
\end{proof}

If $\succeq_X=\succeq_Y$, the same measure can represent both preorders.
In this case, we choose $\mu_X=\mu_Y$.

Since $\mu_X(\varnothing)=0$, we have $\mu_X(A)>0$ iff $A\succ_X\varnothing$.
By the definition of $\Diamond$ and the choice $\varphi_\varnothing=\bot$, this is equivalent to $\Diamond\varphi_A\in^* X$.

\subsection{Weight Assignment}\label{sec:weight-assigment}

Now we construct a weighted model $\M^*=(W^*,S^*,V^*)$ in which each formula $\chi\in S_n$ is true at $X\in W^*$ iff $\chi\in^* X$.
Recall $\neg\theta\in x_0$ where $x_0\in W_0$.
Denote $X_0=[x_0]$.
Let $W^*\subseteq W_1$ contain $X_0$, and let $V^*(p):=V_1(p)\cap W^*$ for each variable $p$.
Hence, $\M^*$ is a weighted countermodel to $\theta$.

By Lemma~\ref{lem:measure}, $\mu_X$ represents the comparisons in $X$.
The measure $\mu_X(A)$ gives the total for an atom $A$ at $X$.
To form the row at $X$, we must decide which worlds in $A$ receive positive weight.
Let $Q$ record these choices. Its edges will be the positive entries of $S^*$.

An atom with positive weight at $X$ must contain a successor to receive that weight.
Also, since each chosen successor must receive a positive weight, an atom with weight zero cannot contain any successor.
Hence, for every $X\in W^*$ and $A\in\mathcal A$, the basic requirement for $Q$ is:
\begin{equation}\label{eq:atomic-witness}
    Q(X)\cap A\ne\varnothing\iff\mu_X(A)>0.
\end{equation}
For each $Q$ satisfying \eqref{eq:atomic-witness}, we construct a matrix $S^*$ with $R_{S^*}=Q$.
In the completeness proof, we choose $W^*$ and $Q$ for different frame classes.
The construction of $S^*$ from a given $Q$ can be the same in each case.

Let $q_X(A):=|Q(X)\cap A|$.
If $q_X(A)>0$, we divide $\mu_X(A)$ equally among the successors in $Q(X)\cap A$.
Each receives $\mu_X(A)/q_X(A)$.
To obtain integer weights, we multiply each share by the least positive common multiple $D$ of all nonzero $q_X(A)$ with $D=1$ if all $q_X(A)$ are zero.
Define $S^*$ on $W^*\times W^*$ by
$$S^*(X,Y):=\begin{cases}
    D\mu_X(A_Y)/q_X(A_Y), & \text{if $XQY$},\\
    0, & \text{otherwise}.
\end{cases}$$
For $X\in W^*$ and $A\subseteq W_1$, let $s_X^*(A):=\sum_{Y\in A\cap W^*}S^*(X,Y)$.

We now check that $S^*$ has the chosen support and preserves the comparisons between events.

\begin{proposition}\label{prop:weight-assignment}
    Suppose $Q$ satisfies \eqref{eq:atomic-witness}.
    \begin{enumerate}
        \item
        $R_{S^*}=Q$.

        \item
        For every $X\in W^*$ and $A\in B_n$, $s_X^*(A)=D\mu_X(A)$.

        \item
        For $X,Y\in W^*$, if $\mu_X=\mu_Y$ and $Q(X)=Q(Y)$, then $S^*(X,-)=S^*(Y,-)$.
    \end{enumerate}
\end{proposition}

\begin{proof}
    \begin{enumerate}
        \item
        If $XQY$, then $q_X(A_Y)>0$ since $Y\in Q(X)\cap A_Y$, and $\mu_X(A_Y)>0$ by \eqref{eq:atomic-witness}.
        Hence, $S^*(X,Y)>0$ iff $XQY$, so $R_{S^*}=Q$.
        \item
        For $X\in W^*$ and $A\subseteq W_1$, if an atom $B$ has $q_X(B)>0$, then
        $$s_X^*(B)=q_X(B)\cdot\frac{D\mu_X(B)}{q_X(B)}=D\mu_X(B).$$
        If $q_X(B)=0$, then $s_X^*(B)=0$ since $R_{S^*}=Q$, and $\mu_X(B)=0$ by \eqref{eq:atomic-witness}.
        Summing over the atoms contained in $A$ and using additivity, we obtain $s_X^*(A)=D\mu_X(A)$ for every event $A$.
        \item
        If $\mu_X=\mu_Y$ and $Q(X)=Q(Y)$, then $q_X(A)=q_Y(A)$ for every atom $A$.
        By the definition of $S^*$, the rows at $X$ and $Y$ are equal.
        \qedhere
    \end{enumerate}
\end{proof}

\begin{lemma}[Truth lemma in the weighted model]\label{lem:weightedtruth}
    Suppose $Q$ satisfies \eqref{eq:atomic-witness}.
    For every $X\in W^*$ and $\chi\in S_n$, $\M^*,X\models\chi$ iff $\chi\in^* X$.
    In particular, $\M^*,X_0\not\models\theta$.
\end{lemma}

\begin{proof}
    We prove $\sem{\chi}^{\M^*}=U(\chi)\cap W^*$ by induction on the construction of $\chi$.
    \begin{itemize}
        \item
        For a variable $p$, $\sem{p}^{\M^*}=V^*(p)=V_1(p)\cap W^*=U(p)\cap W^*$.
        \item
        For the cases of negation and conjunction, the claim follows from the induction hypothesis and the identities $U(\neg\varphi)=W_1\setminus U(\varphi)$ and $U(\varphi\wedge\psi)=U(\varphi)\cap U(\psi)$.
        \item
        For $(\C{\varphi,\psi})$, fix any $X\in W^*$.
        Given any $\eta\in\{\varphi,\psi\}$, by the induction hypothesis $\sem{\eta}^{\M^*}=U(\eta)\cap W^*$.
        Thus, the count for $\eta$ at $X$ is $\sum_{Y\in U(\eta)\cap W^*}S^*(X,Y)=s_X^*(U(\eta))$.
        Hence,
        \begin{align*}
            \M^*,X\models\chi
            &\iff s_X^*(U(\varphi))\ge s_X^*(U(\psi))\\
            &\iff D\mu_X(U(\varphi))\ge D\mu_X(U(\psi)) && \text{By Proposition~\ref{prop:weight-assignment}(2)}\\
            &\iff \mu_X(U(\varphi))\ge\mu_X(U(\psi))\\
            &\iff U(\varphi)\succeq_X U(\psi) && \text{By Lemma~\ref{lem:measure}}\\
            &\iff \chi\in^* X. && \text{By the definition of $\succeq_X$}
        \end{align*}
        Since $X$ was arbitrary, $\sem{\chi}^{\M^*}=U(\chi)\cap W^*$.
        \qedhere
    \end{itemize}
\end{proof}

Note that $R_1$ is a natural choice for $Q$ when $W^*=W_1$.
Let $X\in W_1$ and $A\in\mathcal A$.
Since $A=U(\varphi_A)$ and $\Diamond\varphi_A\in S_{n+1}$, we have
$$\mu_X(A)>0\iff\Diamond\varphi_A\in^* X\iff\exists x\in X\,\exists y\in W_0\,(xR_0y\wedge[y]\in A)\iff R_1(X)\cap A\ne\varnothing.$$
The first equivalence uses Lemma~\ref{lem:measure} and the definition of $\Diamond$.
The second uses the definition of $\in^*$ and Lemma~\ref{lem:canonical-successors}.
The last follows from the definition of $R_1$.
Thus, $R_1$ satisfies \eqref{eq:atomic-witness}.

For some frame classes, this choice has already permitted the required realization.
However, we may need a different domain or relation in more complex cases.

\section{Completeness}\label{sec:complete}
\begin{theorem}[Completeness]\label{thm:completeness}
    In $\Lang_\#$, each system in Table~\ref{tab:systems} is sound and weakly complete for the class of image-finite Kripke frames with the corresponding property.
\end{theorem}

\begin{proof}[Proof Outline]
    Soundness follows from Proposition~\ref{prop:newsound}.

    For completeness, fix a system $H$ in Table~\ref{tab:systems} and a formula $\theta\in\Lang_\#$ with $\nvdash_H\theta$.
    Let $X_0=[x_0]$ as in Section~\ref{sec:model}, so that $\neg\theta\in^* X_0$.
    We seek a domain $W^*\subseteq W_1$ and a relation $Q$ on $W^*$ that meet two requirements.
    \begin{itemize}
        \item
        $X_0\in W^*$ and $Q$ satisfies \eqref{eq:atomic-witness}.

        \item
        The choices of $W^*$ and $Q$ must allow us to find an exact realization on an image-finite Kripke frame with the required property, possibly after replacing its rows by equivalent ones.
    \end{itemize}

    By Lemma~\ref{lem:weightedtruth}, the first requirement ensures that $\M^*,X_0\not\models\theta$.
    By Lemma~\ref{lem:copy-realization}, the second requirement ensures that $\theta$ has a Kripke countermodel in the required class.
\end{proof}

Note that the Euclidean construction and the transitive construction below give finite countermodels.
For symmetry, Proposition~\ref{prop:finite-symmetric-countermodel} gives a finite countermodel by restricting the image-finite one.
Hence, each of the three systems is also weakly complete for the finite frames in its class.

We now consider the frame classes in turn.
In each case, we choose a domain $W^*$ containing $X_0$ and a relation $Q$ on it, then show that $Q$ satisfies \eqref{eq:atomic-witness} and that the resulting weighted model has the required realization.

\subsection{Symmetry}

For $H=\Bf$, we take $W^*=W_1$ and $Q=R_1$.
The first requirement holds because $X_0\in W_1$ and $R_1$ satisfies \eqref{eq:atomic-witness} by Section~\ref{sec:model}.
The following proposition verifies the second requirement.

\begin{proposition}[Symmetric realization]\label{prop:symmetric-realization}
    The weighted frame $(W_1,S^*)$ has an image-finite symmetric exact realization.
\end{proposition}

\begin{proof}
    Since $H$ contains $(\B)$, the standard canonical-frame argument shows that $R_0$ is symmetric \cite[proof of Theorem~4.28]{BlackburnEtAl2001}.
    If $XR_1Y$, choose $x\in X$ and $y\in Y$ with $xR_0y$.
    Then $yR_0x$, so $YR_1X$ by the definition of $R_1$.
    Thus, $R_{S^*}=R_1$ is symmetric by Proposition~\ref{prop:weight-assignment}(1).

    By Proposition~\ref{prop:exact-properties}, $(W_1,S^*)$ has a symmetric exact realization $(Z,R,\pi)$.
    For every $b\in Z$, exactness implies $|R(b)|=\sum_{Y\in W_1}S^*(\pi(b),Y)<\aleph_0$.
    Hence, the realization is image-finite.
\end{proof}

Hence, $\theta$ has an image-finite symmetric Kripke countermodel by the proof outline of Theorem~\ref{thm:completeness}.
To obtain completeness also for finite symmetric frames, we restrict the countermodel to a finite set of worlds.

\begin{proposition}[Finite symmetric countermodels]\label{prop:finite-symmetric-countermodel}
    Every formula in $\Lang_\#$ that is false in an image-finite symmetric Kripke model is false in a finite symmetric Kripke model.
\end{proposition}

\begin{proof}
    Let $\M=(Z,R,V)$ be an image-finite symmetric Kripke model, with $\M,a\not\models\theta$ where $d(\theta)=n$.
    Let $Z'$ consist of the worlds reachable from $a$ in at most $n$ steps, and let $\M'$ be the model induced on $Z'$.
    Since $\M$ is image-finite, $Z'$ is finite.
    Also, $R\cap(Z'\times Z')$ is symmetric.

    We show by induction on $\chi$ that $\M,b\models\chi$ iff $\M',b\models\chi$ whenever $b$ is reachable from $a$ in $j$ steps and $j+d(\chi)\le n$.
    \begin{itemize}
        \item
        \textit{Atomic and Boolean cases.}
        The atomic cases follow from $V'(p)=V(p)\cap Z'$, and the Boolean cases follow from the induction hypothesis.

        \item
        \textit{Comparison case.}
        Let $\chi=(\C{\varphi,\psi})$.
        Since $d(\chi)\ge1$, we have $j<n$.
        Every successor of $b$ is reachable from $a$ in $j+1$ steps and hence belongs to $Z'$.
        Thus, $b$ has the same successors in both models.
        For each $\eta\in\{\varphi,\psi\}$, we have $j+1+d(\eta)\le n$, so the induction hypothesis applies at every successor of $b$.
        Hence,
        \begin{align*}
            \M,b\models\chi
            &\iff |R(b)\cap\sem{\varphi}^{\M}|\ge|R(b)\cap\sem{\psi}^{\M}|\\
            &\iff |R(b)\cap\sem{\varphi}^{\M'}|\ge|R(b)\cap\sem{\psi}^{\M'}| && \text{By the induction hypothesis}\\
            &\iff \M',b\models\chi. && \text{Since all successors of $b$ remain}
        \end{align*}
    \end{itemize}
    With $b=a$, $j=0$, and $\chi=\theta$, $\M',a\not\models\theta$.
    Thus, $\M'$ is a finite symmetric countermodel to $\theta$.
\end{proof}

\subsection{Euclideanness}

For $H=\Ef$, we do not use $Q=R_1$, since $R_1$ may not be Euclidean.
Indeed, edges of $R_1$ from the same class may come from different representatives.
See the following example.

\Needspace{15\baselineskip}
\begin{example}[Filtration and Euclideanness]\label{ex:euclidean-filtration}
    Group the points of the Euclidean frame in Figure~\ref{fig:euclidean-filtration} by formulas in $p$ of depth at most one.
    Then $x_1$ and $x_2$ merge into $X$, while $y_1$ and $y_2$ are separated by $\Diamond\neg p$.
    The edges $XR_1Y_1$ and $XR_1Y_2$ come from $x_1Ry_1$ and $x_2Ry_2$, yet neither $Y_1R_1Y_2$ nor $Y_2R_1Y_1$ holds, so $R_1$ is not Euclidean.
    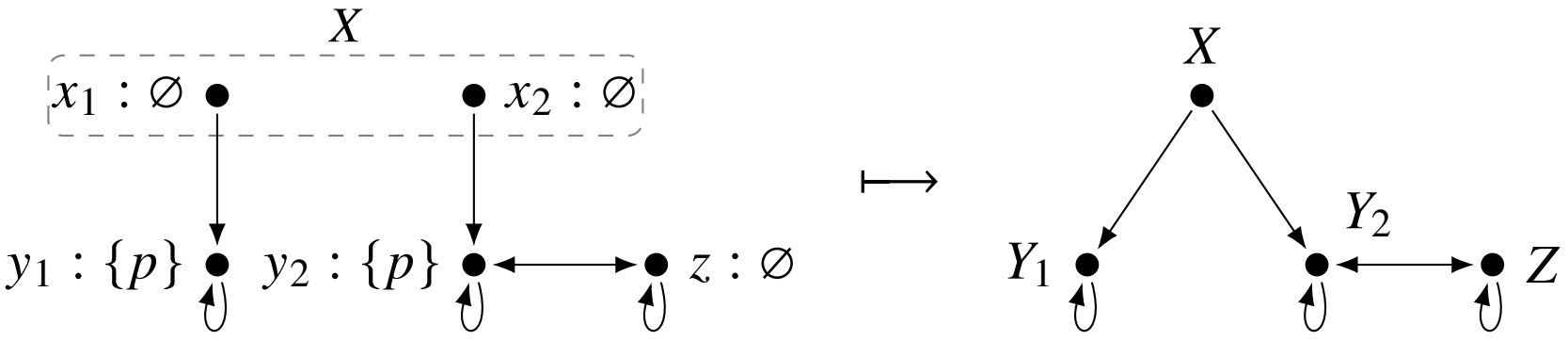
\begin{figure}[H]
    \centering
    \begin{tikzpicture}[
        x=.95cm,y=.88cm,
        point/.style={circle,fill,inner sep=1.65pt},
        arr/.style={-{Latex[length=1.6mm]},shorten <=1.1pt,shorten >=1.1pt},
        pair/.style={{Latex[length=1.6mm]}-{Latex[length=1.6mm]},shorten <=1.1pt,shorten >=1.1pt}
    ]
        \begin{scope}
            \draw[rounded corners=3pt,dashed,draw=black!50] (-2.35,1.58) rectangle (2.05,2.22);
            \node[font=\small] at (-.15,2.46) {$X$};
            \node[point,label=left:{$x_1:\varnothing$}] (x1) at (-1.1,1.9) {};
            \node[point,label=right:{$x_2:\varnothing$}] (x2) at (.8,1.9) {};
            \node[point,label=left:{$y_1:\{p\}$}] (y1) at (-1.1,.55) {};
            \node[point,label=left:{$y_2:\{p\}$}] (y2) at (.8,.55) {};
            \node[point,label=right:{$z:\varnothing$}] (z) at (2.15,.55) {};
            \draw[arr] (x1) -- (y1);
            \draw[arr] (y1) edge[loop below,min distance=4.8mm,looseness=8] (y1);
            \draw[arr] (x2) -- (y2);
            \draw[arr] (y2) edge[loop below,min distance=4.8mm,looseness=8] (y2);
            \draw[arr] (z) edge[loop below,min distance=4.8mm,looseness=8] (z);
            \draw[pair] (y2) -- (z);
            \node[font=\small] at (.45,-.65) {(a) Before filtration};
        \end{scope}
        \node at (3.95,1.2) {$\longmapsto$};
        \begin{scope}[xshift=5.5cm]
            \node[point,label=above:$X$] (X) at (.4,1.9) {};
            \node[point,label=left:$Y_1$] (Y1) at (-.45,.55) {};
            \node[point,label=above right:$Y_2$] (Y2) at (1.25,.55) {};
            \node[point,label=right:$Z$] (Z) at (2.55,.55) {};
            \draw[arr] (X) -- (Y1);
            \draw[arr] (X) -- (Y2);
            \draw[arr] (Y1) edge[loop below,min distance=4.8mm,looseness=8] (Y1);
            \draw[arr] (Y2) edge[loop below,min distance=4.8mm,looseness=8] (Y2);
            \draw[arr] (Z) edge[loop below,min distance=4.8mm,looseness=8] (Z);
            \draw[pair] (Y2) -- (Z);
            \node[font=\small] at (1.05,-.65) {(b) After filtration};
        \end{scope}
    \end{tikzpicture}
    \caption{Loss of Euclideanness under filtration.}\label{fig:euclidean-filtration}
\end{figure}
\end{example}

Thus, we need to choose a new relation $E$ as $Q$ on it.
To simplify the choice of $E$, we work on a subset of $W_1$ containing $X_0$.

If $R_0(x_0)=\varnothing$, take $W^*=\{X_0\}$ and $E=\varnothing$.
By Lemma~\ref{lem:canonical-successors}, $\Diamond\varphi_A\notin x_0$ for every atom $A$, so $\mu_{X_0}(A)=0$.
Thus, \eqref{eq:atomic-witness} holds, and the resulting matrix is zero.
The one-point model is already a finite Euclidean Kripke countermodel by Lemma~\ref{lem:weightedtruth}.

Otherwise, choose $b\in R_0(x_0)$.
Let $C:=R_0(b)$ and $C^*:=\{[c]\mid c\in C\}$.
Take $W^*:=\{X_0\}\cup C^*$ where $X_0=[x_0]$.
Define $E$ by
$$E(Y):=\begin{cases}
    C^*,&\text{if $Y\in C^*$,}\\
    \{[y]\mid x_0R_0y\},&\text{if $Y=X_0\notin C^*$.}
\end{cases}$$
To see why this definition gives the desired successors, we first describe the successor sets of the representatives in $C$.
Since $H$ contains $(\5)$, the standard canonical-frame argument shows that $R_0$ is Euclidean \cite[Section~4.3]{BlackburnEtAl2001}.
Thus, $xR_0y$ implies $R_0(x)\subseteq R_0(y)$.
In particular, $x_0R_0b$ implies $R_0(x_0)\subseteq R_0(b)=C$ and $bR_0b$.
For $c\in C$, $bR_0c$ and $bR_0b$ imply $cR_0b$.
Since $bR_0c$ and $cR_0b$, we have $R_0(b)\subseteq R_0(c)\subseteq R_0(b)$, so $R_0(c)=R_0(b)=C$.

The following proposition verifies the first requirement.

\begin{proposition}\label{prop:euclidean-successors}
    $X_0\in W^*$ and $Q=E$ satisfies \eqref{eq:atomic-witness}.
\end{proposition}

\begin{proof}
    Clearly, $X_0\in W^*$.
    Fix $Y\in W^*$.
    If $Y\in C^*$, choose $y\in C$ with $[y]=Y$.
    Otherwise, $Y=X_0$, and we choose $y=x_0$.
    In either case, $E(Y)=\{[z]\mid yR_0z\}$.
    Since $\Diamond\varphi_A\in S_{n+1}$, for every atom $A$ we have
    \begin{align*}
        E(Y)\cap A\ne\varnothing
        &\iff \exists Z\in W^*\,(YQZ\wedge Z\in A)\\
        &\iff \exists z\in W_0\,(yR_0z\wedge\varphi_A\in z)\\
        &\iff \Diamond\varphi_A\in y && \text{By Lemma~\ref{lem:canonical-successors}}\\
        &\iff \Diamond\varphi_A\in^* Y && \text{By Definition of $\in^*$}\\
        &\iff \mu_Y(A)>0. && \text{By Lemma~\ref{lem:measure} and Definition of $\Diamond$}
        \qedhere
    \end{align*}
\end{proof}

For the second requirement, we show $E$ is Euclidean and use $\CA$ to make the rows agree in $C^*$.

\begin{proposition}[Euclidean realization]\label{prop:euclidean-realization}
    There is a matrix $S'$ on $W^*$ with rows equivalent to those of $S^*$ such that $(W^*,S')$ has a finite Euclidean exact realization.
\end{proposition}

\begin{proof}
    By the construction in the proof of Theorem~\ref{thm:realization}(2), it suffices to show that $(W^*,S^*)\models\{(\5),\CA\}$.
    By Proposition~\ref{prop:weight-assignment}(1), $R_{S^*}=Q=E$.
    Thus, by Proposition~\ref{prop:weighted-axioms}(1) and (3), we must show that $Q$ is Euclidean and that successors of the same world agree on all comparisons.

    \begin{itemize}
        \item
        \textit{Euclideanness.}
        For every $Y\in W^*$, $E(Y)\subseteq C^*$.
        If $YEZ$ and $YEU$, then $Z,U\in C^*$.
        Since $E(Z)=C^*$, we have $ZEU$.
        Hence, $E$ is Euclidean.

        \item
        \textit{Comparison Agreement.}
        Since any two $E$-successors of the same world belong to $C^*$, it suffices to show that all worlds in $C^*$ have equal rows in $S^*$.

        Let $c,d\in C$ and let $\alpha=(\C{\varphi_A,\varphi_B})$, where $A,B\in B_n$.
        Since $bR_0c$ and $bR_0d$, we have
        \begin{align*}
            \alpha\in c
            &\Longrightarrow \Diamond\alpha\in b && \text{By Lemma~\ref{lem:canonical-successors}}\\
            &\Longrightarrow \Box\alpha\in b && \text{By $\CA$}\\
            &\Longrightarrow \alpha\in d. && \text{Since $bR_0d$}
        \end{align*}
        Interchanging $c,d$, we obtain $\succeq_Y=\succeq_Z$ for all $Y,Z\in C^*$, so $\mu_Y=\mu_Z$ by our choice of representing measures.
        Since their successor sets are all $C^*$, their rows in $S^*$ are equal by Proposition~\ref{prop:weight-assignment}(3).
        Thus, they agree on all comparisons between subsets of $W^*$.
        \qedhere
    \end{itemize}
\end{proof}

Hence, $\theta$ has a finite Euclidean Kripke countermodel by the proof outline of Theorem~\ref{thm:completeness}.

\Needspace{22\baselineskip}
\subsection{Transitivity}

For $H=\Hf$, we take $W^*=W_1$.
However, as in the Euclidean case, $R_1$ need not be transitive.
See the following example.

\begin{example}[Filtration and transitivity]\label{ex:filtration}
    Group the points of the transitive frame in Figure~\ref{fig:filtration} by agreement on formulas in $p$ of depth at most one.
    Then $y_1$ and $y_2$ merge into $Y$, while $z_1$ and $z_2$ are separated by $\Diamond p$.
    The edges $XR_1Y$ and $YR_1Z_2$ come from $xRy_1$ and $y_2Rz_2$, yet $(X,Z_2)\notin R_1$, so $R_1$ is not transitive.
    \begin{figure}[H]
    \centering
    \begin{tikzpicture}[
        x=.95cm,y=.88cm,
        point/.style={circle,fill,inner sep=1.65pt},
        arr/.style={-{Latex[length=1.6mm]},shorten <=1.1pt,shorten >=1.1pt}
    ]
        \begin{scope}
            \draw[rounded corners=3pt,dashed,draw=black!50] (-2.45,.70) rectangle (2.35,1.34);
            \node[font=\small] at (0,1.53) {$Y$};
            \node[point,label=left:{$x:\{p\}$}] (x) at (-1.1,2.23) {};
            \node[point,label=left:{$y_1:\varnothing$}] (y1) at (-1.1,1.02) {};
            \node[point,label=right:{$y_2:\varnothing$}] (y2) at (1.0,1.02) {};
            \node[point,label=left:{$z_1:\{p\}$}] (z1) at (-1.1,-.19) {};
            \node[point,label=right:{$z_2:\{p\}$}] (z2) at (1.0,-.19) {};
            \draw[arr] (x) -- (y1);
            \draw[arr] (y1) -- (z1);
            \draw[arr] (x) to[bend left=32] (z1);
            \draw[arr] (y2) -- (z2);
            \draw[arr] (z2) edge[loop below,min distance=4.8mm,looseness=8] (z2);
            \node[font=\small] at (0,-1.00) {(a) Before filtration};
        \end{scope}
        \node at (3.25,1.02) {$\longmapsto$};
        \begin{scope}[xshift=4.45cm]
            \node[point,label=above:$X$] (X) at (.35,2.23) {};
            \node[point,label=left:$Y$] (Y) at (.35,1.02) {};
            \node[point,label=left:$Z_1$] (Z1) at (-.65,-.19) {};
            \node[point,label=right:$Z_2$] (Z2) at (1.35,-.19) {};
            \draw[arr] (X) -- (Y);
            \draw[arr] (Y) -- (Z1);
            \draw[arr] (Y) -- (Z2);
            \draw[arr] (X) to[bend right=34] (Z1);
            \draw[arr] (Z2) edge[loop below,min distance=4.8mm,looseness=8] (Z2);
            \node[font=\small] at (.35,-1.00) {(b) After filtration};
        \end{scope}
    \end{tikzpicture}
    \caption{Loss of transitivity under filtration.}\label{fig:filtration}
\end{figure}
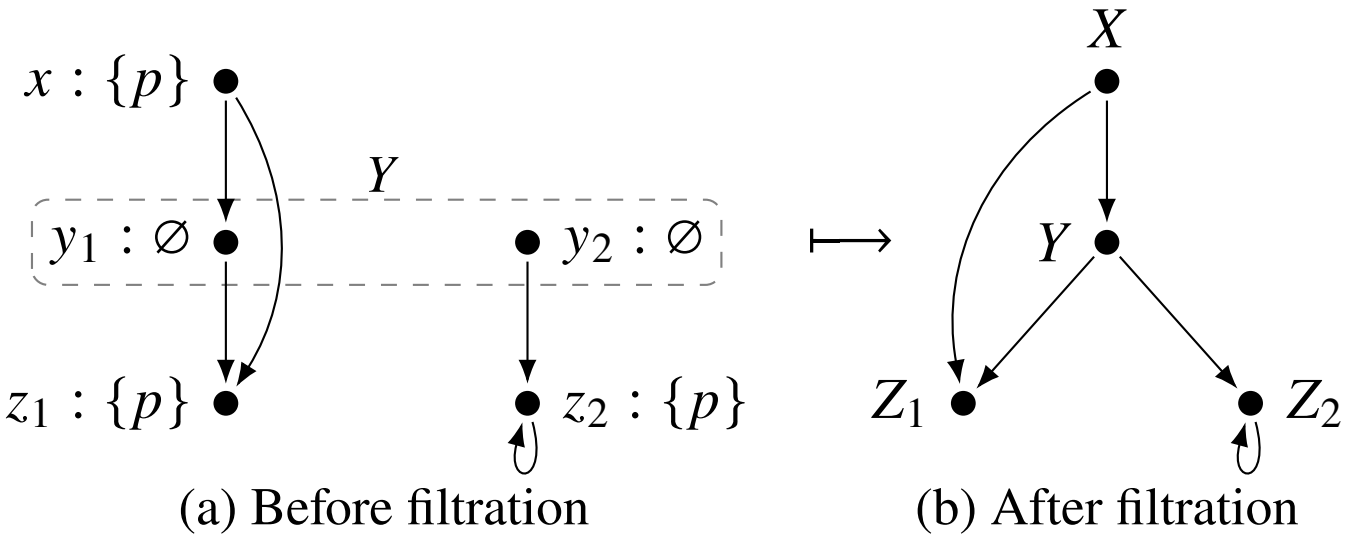
\end{example}

It is natural to extend $R_1$ to its transitive closure $R_1^+$.
Here $XR_1^+Y$ means that there is an $R_1$-path of positive length from $X$ to $Y$.
We must check that $R_1^+$ still satisfies \eqref{eq:atomic-witness}.
The next lemma also shows that points in the same $R_1^+$-cluster assign positive weight to the same atoms.

\begin{lemma}[Diamond formulas along paths]\label{lem:paths}
    Let $\varphi\in S_n$ and $X,Y\in W_1$.
    \begin{enumerate}
        \item
        If $X=Y$ or $XR_1^+Y$, then $\Diamond\varphi\in^*Y\Longrightarrow\Diamond\varphi\in^*X$.

        \item
        If $XR_1^+Y$, then $\varphi\in^*Y\Longrightarrow\Diamond\varphi\in^*X$.
    \end{enumerate}
\end{lemma}

\begin{proof}
    Since $H$ contains $(\4)$, the standard argument shows $R_0$ is transitive \cite[proof of Theorem~4.27]{BlackburnEtAl2001}.
    Also, $\varphi,\Diamond\varphi\in S_{n+1}$, so their membership is the same for all representatives of a class.

    \begin{enumerate}
        \item
        Clearly, if $X=Y$, (1) holds trivially.
        For $UR_1V$, choose $u\in U$ and $v\in V$ with $uR_0v$.
        Then
        \begin{align*}
            \Diamond\varphi\in^*V
            &\Longrightarrow \Diamond\varphi\in v\\
            &\Longrightarrow \exists z\in W_0\,(vR_0z\wedge\varphi\in z)
            && \text{By Lemma~\ref{lem:canonical-successors}}\\
            &\Longrightarrow \exists z\in W_0\,(uR_0z\wedge\varphi\in z)
            && \text{By Transitivity}\\
            &\Longrightarrow \Diamond\varphi\in^*U.
            && \text{By Lemma~\ref{lem:canonical-successors}}
        \end{align*}
        For a path $X=U_0R_1U_1\cdots R_1U_k=Y$, apply this implication for $i=k-1,\ldots,0$.

        \item
        Choose an $R_1$-path $X=U_0R_1U_1\cdots R_1U_k=Y$ with $k\ge1$, and let $U=U_{k-1}$.
        Since $UR_1Y$, choose $u\in U$ and $y\in Y$ with $uR_0y$.
        By Lemma~\ref{lem:canonical-successors},
        $$\varphi\in^*Y\Longrightarrow\varphi\in y\Longrightarrow\Diamond\varphi\in u\Longrightarrow\Diamond\varphi\in^*U.$$
        Applying (1) to the path from $X$ to $U$, we obtain $\Diamond\varphi\in^*X$.
        \qedhere
    \end{enumerate}
\end{proof}

To meet the second requirement, we apply Theorem~\ref{thm:realization}(1).
By Proposition~\ref{prop:weighted-axioms}(1) and (4), it suffices to choose a transitive support relation $Q$ whose clusters have equivalent rows.
However, $R_1^+$ may not meet the condition.
See the following example.

\begin{example}\label{ex:cluster-comparisons}
    Group the points of the transitive frame in Figure~\ref{fig:cluster-comparisons} by agreement on formulas in $p$ of depth at most one.
    Then $a_1,a_2$ merge into $A$, while $b$ and $c$ are separated by $\Diamond p$.
    Here $R_1^+=R_1$ and $\{A,B\}$ is a cluster.
    However, for $\alpha=(\C{p,\neg p})$, we have $\alpha\in^*A$ and $\alpha\notin^*B$.
    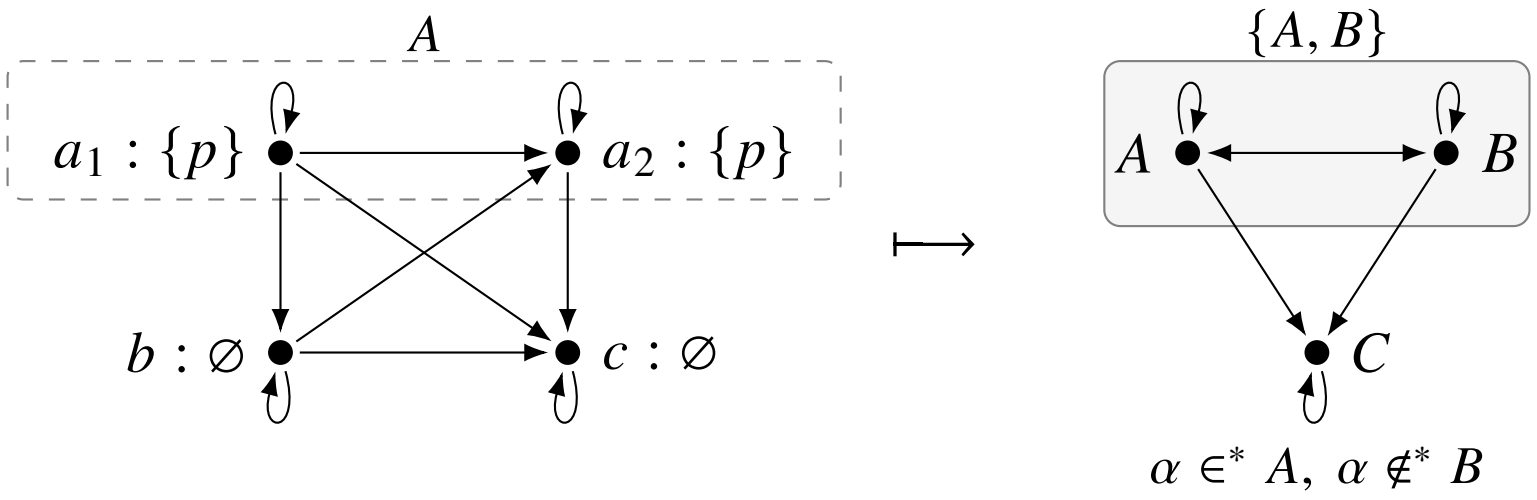
\begin{figure}[H]
    \centering
    \begin{tikzpicture}[
        x=.95cm,y=.88cm,
        point/.style={circle,fill,inner sep=1.65pt},
        arr/.style={-{Latex[length=1.6mm]},shorten <=1.1pt,shorten >=1.1pt},
        pair/.style={{Latex[length=1.6mm]}-{Latex[length=1.6mm]},shorten <=1.1pt,shorten >=1.1pt}
    ]
        \begin{scope}
            \draw[rounded corners=3pt,dashed,draw=black!50] (-2.90,1.00) rectangle (2.90,2.04);
            \node[font=\small] at (0,2.25) {$A$};
            \node[point,label=left:{$a_1:\{p\}$}] (a1) at (-1.0,1.35) {};
            \node[point,label=right:{$a_2:\{p\}$}] (a2) at (1.0,1.35) {};
            \node[point,label=left:{$b:\varnothing$}] (b) at (-1.0,-.15) {};
            \node[point,label=right:{$c:\varnothing$}] (c) at (1.0,-.15) {};
            \draw[arr] (a1) -- (b);
            \draw[arr] (b) -- (a2);
            \draw[arr] (a2) -- (c);
            \draw[arr] (a1) -- (a2);
            \draw[arr] (a1) -- (c);
            \draw[arr] (b) -- (c);
            \draw[arr] (a1) edge[loop above,min distance=4.8mm,looseness=8] (a1);
            \draw[arr] (a2) edge[loop above,min distance=4.8mm,looseness=8] (a2);
            \draw[arr] (b) edge[loop below,min distance=4.8mm,looseness=8] (b);
            \draw[arr] (c) edge[loop below,min distance=4.8mm,looseness=8] (c);
            \node[font=\small] at (0,-1.57) {(a) Before filtration};
        \end{scope}
        \node at (3.55,.65) {$\longmapsto$};
        \begin{scope}[xshift=5.05cm]
            \draw[rounded corners=3pt,draw=black!50,fill=black!4] (-.58,.80) rectangle (2.38,2.04);
            \node[font=\small] at (.9,2.25) {$\{A,B\}$};
            \node[point,label=left:$A$] (A) at (0,1.35) {};
            \node[point,label=right:$B$] (B) at (1.8,1.35) {};
            \node[point,label=right:$C$] (C) at (.9,-.15) {};
            \draw[pair] (A) -- (B);
            \draw[arr] (A) -- (C);
            \draw[arr] (B) -- (C);
            \draw[arr] (A) edge[loop above,min distance=4.8mm,looseness=8] (A);
            \draw[arr] (B) edge[loop above,min distance=4.8mm,looseness=8] (B);
            \draw[arr] (C) edge[loop below,min distance=4.8mm,looseness=8] (C);
            \node[font=\small] at (.9,-1.02) {$\alpha\in^*A,\ \alpha\notin^*B$};
            \node[font=\small] at (.9,-1.57) {(b) After filtration};
        \end{scope}
    \end{tikzpicture}
    \caption{Different comparisons in one cluster.}\label{fig:cluster-comparisons}
\end{figure}
\end{example}

Therefore, we need to remove some edges within these clusters so that worlds with different comparisons belong to different clusters.
The remaining edges must still satisfy \eqref{eq:atomic-witness}.

For each $R_1^+$-cluster $C$, we use $\GS$ to find a canonical point whose successor classes in $C$ agree on comparisons.
We first define a guard that identifies the canonical points whose classes lie in $C$.

By Lemma~\ref{lem:finite-records}, choose $\rho_1,\ldots,\rho_l$ representing all provable-equivalence classes of $S_{n+1}$.
For $X\in W_1$, define
$$\delta_X:=\bigwedge_{\substack{1\le i\le l\\\rho_i\in^*X}}\rho_i\wedge\bigwedge_{\substack{1\le i\le l\\\rho_i\notin^*X}}\neg\rho_i.$$
Then $\delta_X\in x$ iff $[x]=X$.
For each $R_1^+$-cluster $C$, define $\gamma_C:=\bigvee_{X\in C}\delta_X$.
Hence, $\gamma_C\in x$ iff $[x]\in C$.
The axiom $\GS$ concerns one comparison.
We use the following finite form to treat all comparisons between events in $B_n$ at once.
For any formula $\gamma$ and comparisons $\alpha_1,\ldots,\alpha_m$, where $m\ge0$, we have
\begin{equation}\tag{$\GS_m$}\label{eq:finite-stabilization}
    \vdash_H\Diamond\gamma\to\Diamond\left(\gamma\wedge\bigwedge_{i=1}^m\bigl[\Box(\gamma\to\alpha_i)\vee\Box(\gamma\to\neg\alpha_i)\bigr]\right).
\end{equation}
Its derivation from $(\4)$ and $\GS$ is given in Appendix~\ref{app:finite-stabilization}.

\begin{lemma}[Stabilization in a cluster]\label{lem:stabilization}
    For each $R_1^+$-cluster $C$, there is $y_C\in W_0$ with $[y_C]\in C$ such that $\succeq_{[z]}=\succeq_{[z']}$ on $B_n$ whenever $z,z'\in R_0(y_C)$ and $[z],[z']\in C$.
\end{lemma}

\begin{proof}
    For $A,B\in B_n$, let $\alpha_{A,B}:=(\C{\varphi_A,\varphi_B})$.
    Choose $a\in W_0$ with $[a]\in C$.
    If $\Diamond\gamma_C\notin a$, then $[z]\notin C$ for every $z\in R_0(a)$ by Lemma~\ref{lem:canonical-successors}.
    Thus, it holds with $y_C=a$.

    Otherwise, by \eqref{eq:finite-stabilization} and Lemma~\ref{lem:canonical-successors}, there is $y_C\in R_0(a)$ with $[y_C]\in C$ such that, for every $A,B\in B_n$, either $\Box(\gamma_C\to\alpha_{A,B})\in y_C$ or $\Box(\gamma_C\to\neg\alpha_{A,B})\in y_C$.

    Let $z,z'\in R_0(y_C)$ with $[z],[z']\in C$.
    Then $\gamma_C\in z\cap z'$.
    By the selected boxed formula and maximal consistency, either $\alpha_{A,B}$ or $\neg\alpha_{A,B}$ belongs to both points.
    Hence, for every $A,B\in B_n$,
    $$A\succeq_{[z]}B\iff\alpha_{A,B}\in z\iff\alpha_{A,B}\in z'\iff A\succeq_{[z']}B.$$
    Thus, $\succeq_{[z]}=\succeq_{[z']}$ on $B_n$, as required.
\end{proof}

We now restrict $R_1^+$ as in \textcite[Section~6]{GoldblattHodkinson2018} to avoid cases in Example~\ref{ex:cluster-comparisons}.
For each cluster $C$, choose $y_C$ as in Lemma~\ref{lem:stabilization} and define its \emph{nucleus} by
$$C^\circ:=\{[z]\in C\mid y_CR_0z\}.$$
We use $C^\circ$ to retain classes that agree on every comparison on $B_n$.
Let $C_X$ be the $R_1^+$-cluster of $X$.
We obtain $R^\circ$ from $R_1^+$ by keeping all edges between distinct clusters.
Within each cluster $C$, we delete every edge whose target lies outside $C^\circ$.
Thus, $R^\circ$ is the relation on $W^*$ defined by
$$XR^\circ Y\iff (XR_1^+Y)\wedge(C_X\ne C_Y\vee Y\in C_X^\circ).$$

For every $X\in C$, $R^\circ(X)\cap C=C^\circ$.
We take $Q=R^\circ$.
Now we can verify the two requirements with $W^*=W_1$ and $Q=R^\circ$.

\begin{proposition}\label{prop:transitive-successors}
    $X_0\in W^*$ and $Q=R^\circ$ satisfies \eqref{eq:atomic-witness}.
\end{proposition}

\begin{proof}
    Clearly, $X_0\in W_1=W^*$.
    Fix $X\in W^*$ and $A\in\mathcal A$.
    We show that $R^\circ(X)\cap A\ne\varnothing$ iff $\mu_X(A)>0$.

    $(\Rightarrow)$
        If $R^\circ(X)\cap A\ne\varnothing$, choose $Z\in Q(X)\cap A$.
        Then
        \begin{align*}
            Z\in Q(X)\cap A
            &\Longrightarrow XR_1^+Z\wedge\varphi_A\in^*Z\\
            &\Longrightarrow \Diamond\varphi_A\in^*X
            && \text{By Lemma~\ref{lem:paths}(2)}\\
            &\Longrightarrow \mu_X(A)>0.
        \end{align*}
        $(\Leftarrow)$
        Suppose $\mu_X(A)>0$.
        Let $C=C_X$ and $Y=[y_C]\in C$.
        Since $X,Y\in C$, Lemma~\ref{lem:paths}(1) implies
        $$\mu_X(A)>0\Longrightarrow\Diamond\varphi_A\in^*X\Longrightarrow\Diamond\varphi_A\in^*Y\Longrightarrow\Diamond\varphi_A\in y_C.$$
        By Lemma~\ref{lem:canonical-successors}, choose $z\in W_0$ such that $y_CR_0z$ and $\varphi_A\in z$.
        For $Z=[z]$, we have $YR_1Z$ and $Z\in A$.
        Since $X=Y$ or $XR_1^+Y$, it follows that $XR_1^+Z$.
        Moreover, $Z\in C$ implies $Z\in C^\circ$ by the definition of $C^\circ$.
        Hence, $XQZ$, so $Z\in Q(X)\cap A$.
\end{proof}

For the second requirement, we show that $R^\circ$ is transitive and that the rows agree within its clusters.

\begin{proposition}[Transitive realization]\label{prop:transitive-realization}
    There is a matrix $S'$ on $W^*$ with rows equivalent to those of $S^*$ such that $(W^*,S')$ has a finite transitive exact realization.
\end{proposition}

\begin{proof}
    By the construction in the proof of Theorem~\ref{thm:realization}(1), it suffices to verify $(W^*,S^*)\models\{(\4),\GS\}$.
    By Proposition~\ref{prop:weight-assignment}(1), $R_{S^*}=Q=R^\circ$.
    We check the two conditions in Proposition~\ref{prop:weighted-axioms}(1)(4).

    \begin{itemize}
        \item
        \textit{Transitivity.}
        Suppose $XR^\circ Y$ and $YR^\circ Z$.
        Then $XR_1^+Z$.
        If $C_X\ne C_Z$, we have $XR^\circ Z$.
        Otherwise, $C_X=C_Z$.
        Since $Z=X$ or $ZR_1^+X$, we also have $YR_1^+X$.
        Hence, $C_Y=C_X=C_Z$.
        Now $YR^\circ Z$ implies $Z\in C_X^\circ$, so again $XR^\circ Z$.

        \item
        \textit{Guarded Stabilization.}
        Let $X,Y$ be distinct points of an $R^\circ$-cluster.
        By the definition of $R^\circ$,
        there is a $R_1^+$-cluster $C$ such that $C_X=C_Y=C$ and $X,Y\in C^\circ$.
        By Lemma~\ref{lem:stabilization}, $\succeq_X=\succeq_Y$ on $B_n$, hence $\mu_X=\mu_Y$ by our choice of measures.
        Also, $R^\circ(X)=R^\circ(Y)$ by transitivity.
        Thus, $S^*(X,-)=S^*(Y,-)$ by Proposition~\ref{prop:weight-assignment}(3), so their comparisons agree.
        \qedhere
    \end{itemize}
\end{proof}

Hence, $\theta$ has a finite transitive Kripke countermodel by the proof outline of Theorem~\ref{thm:completeness}.

\subsection{Further Frame Classes}

\textcite[Sections~3--4]{FuZhao2025} prove completeness for the first five systems in Table~\ref{tab:systems}.
Our method also covers these systems.
With the choices in Table~\ref{tab:further-choices}, the two requirements in the proof outline of Theorem~\ref{thm:completeness} can be checked directly using the preceding results.

For the systems containing $(\Pc_{\ge})$ and $(\Pc_>)$, define $Q_{\Pc}$ on $W_1$ by
$$XQ_{\Pc}Y\iff(\mu_X(A_Y)>0)\wedge(\succeq_X=\succeq_Y),$$
where the preorders are compared on $B_n$.

\begin{table}[!htb]
    \centering
    \begin{tabular}{@{}lll@{}}
        \toprule
        System & $W^*$ & $Q$\\
        \midrule
        $\Kf$ & $W_1$ & $R_1$\\
        $\mathsf{T}^{\mathrm{fin}}(\#)$ & $W_1$ & $R_1$\\
        $\mathsf{K45}^{\mathrm{fin}}(\#)$ & $W_1$ & $Q_{\Pc}$\\
        $\mathsf{KD45}^{\mathrm{fin}}(\#)$ & $W_1$ & $Q_{\Pc}$\\
        $\mathsf{S5}^{\mathrm{fin}}(\#)$ & $W_1$ & $Q_{\Pc}$\\
        \bottomrule
    \end{tabular}
    \caption{Domains and successor relations.}\label{tab:further-choices}
\end{table}

In the last three cases, the persistence schemes imply $R_1\subseteq Q_{\Pc}$. Moreover, $XQ_{\Pc}Y$ implies that $X,Y$ have the same measure and the same $Q_{\Pc}$-successor set, so their rows agree by Proposition~\ref{prop:weight-assignment}(3).

\section{Decidability}\label{sec:decidable}
The realization results allow us to search for weighted countermodels without first constructing their Kripke realizations.

\begin{theorem}[Decidability]\label{thm:decidability}
    For each system in Table~\ref{tab:systems}, validity and satisfiability in $\Lang_\#$ are decidable on the image-finite frames of its class.
\end{theorem}

\begin{proof}
    Fix a system $H$, and let $\mathcal C_H$ be its class of image-finite frames.
    Let $\mathcal W_H$ consist of the finite weighted frames having an exact realization in $\mathcal C_H$.
    For the unrestricted class, every finite weighted frame belongs to $\mathcal W_H$.
    For the other classes, membership in $\mathcal W_H$ is decidable by the conditions in Table~\ref{tab:exact}.
    Given $\theta\in\Lang_\#$, alternate steps of the following two searches.
    \begin{enumerate}
        \item
        \textit{Search for a proof.}
        Enumerate the finite $H$-proofs and stop with ``VALID'' when a proof of $\theta$ appears.
        All axiom instances are effectively enumerable, including $\FC_m$ for every $m\ge1$, and both inference rules are effective.

        \item
        \textit{Search for a countermodel.}
        Enumerate $(W,S)\in\mathcal W_H$.
        For each frame, try all valuations of the variables occurring in $\theta$, assigning the empty set to every other variable.
        Compute the truth sets of the subformulas, starting with $\top$, $\bot$ and variables.
        For each comparison $(\C{\varphi,\psi})$ and each world $x$, compare the sums $\sum_{y\in\sem{\varphi}}S(x,y)$ and $\sum_{y\in\sem{\psi}}S(x,y)$.
        Stop with ``INVALID'' if
        $$\exists x\in W\;((W,S,V),x\not\models\theta).$$
        Each matrix test and each model check takes finitely many steps.
    \end{enumerate}

    By soundness, a proof found in (1) certifies $\models_{\mathcal C_H}\theta$.
    By the definition of $\mathcal W_H$ and Lemma~\ref{lem:copy-realization}, a countermodel found in (2) certifies $\not\models_{\mathcal C_H}\theta$.

    If $\vdash_H\theta$, search (1) eventually finds a proof.
    Otherwise, the completeness constructions provide a finite weighted countermodel whose frame belongs to $\mathcal W_H$, after replacing rows by equivalent ones when necessary.
    Search (2) therefore eventually finds a countermodel.
    Thus, exactly one search halts, and its answer is correct.

    Finally, $\theta$ is satisfiable in $\mathcal C_H$ iff $\not\models_{\mathcal C_H}\neg\theta$.
    Hence, satisfiability is also decidable.
\end{proof}

Appendix~\ref{app:infinite} extends the matrix tests to infinite entries.
For further decision procedures, see \textcite{FuZhao2024}.

\section{Conclusion}\label{sec:conclusion}
We give complete axiomatizations of modal logic with counting for transitive, Euclidean, and symmetric frames, in both the finite and the image-finite cases.
We prove completeness by realizing weighted countermodels, changing their weights when needed.
This method also gives decision procedures and recovers the earlier completeness results.
We give a general construction by stages for exact realizations under a class of first-order frame conditions.

The following questions may suggest directions for future work.
\begin{enumerate}
    \item
    What complete axiomatizations are possible for reflexive transitive frames and their subclasses, such as the confluent ones?
    Can these logics be axiomatized over $\Kf$ by finitely many additional axiom schemes?
    We conjecture that no such finite axiomatization exists.

    \item
    On Kripke frames, transitivity and Euclideanness impose laws on comparisons, such as $\GS$ and $\CA$.
    In weighted models, different weights can give the same comparisons even when the arrows are fixed.
    Can we use this freedom to find a semantics that leads to simpler axiomatizations of the same logics?

    \item
    \textcite{FuZhao2024} give normal-form procedures for reflexive, serial, and several transitive Euclidean classes.
    On frames with at most two successors per world, they prove decidability by translating counting formulas into basic modal formulas.
    Our decision procedures give no explicit time or space bounds.
    What upper bounds can be obtained for the transitive, Euclidean, and symmetric classes?
    Bounds on the size and entries of weighted countermodels may provide a starting point.
\end{enumerate}

\FloatBarrier
\appendix
\section{Auxiliary Proofs}\label{app:finite}

This appendix supplies the proofs used in Sections~\ref{sec:pre}, \ref{sec:real}, and~\ref{sec:complete}.
We keep the notation of those sections.

\subsection{Axioms}\label{app:axioms}

We use the standard derived rules of normal modal logic: box and diamond monotonicity, replacement of provably equivalent formulas, and distribution over finite conjunctions or disjunctions as appropriate \cite[Section~4.1]{BlackburnEtAl2001}.
Necessitation and Invariance justify replacement in comparisons and in the definitions of $\Box$ and $\Diamond$.
In particular, $\Diamond\varphi\leftrightarrow\neg\Box\neg\varphi$ is provable.

For the system $\Kf$, allowing zero true entries in the balance formula does not change the cancellation axioms.
To obtain $\FC_m$ from a version using only positive balance, insert $\top$ just before the last entry of both lists.
The new lists have the same positive number of true entries exactly when the original lists have the same number of true entries.
The inserted comparison $(\C{\top,\top})$ is a theorem by Totality.
Conversely, positive balance implies balance with zero allowed.
Necessitation and Normality transfer these implications to the boxed premises.

\begin{proof}[Remaining soundness checks for Proposition~\ref{prop:newsound}]
    Invariance follows because boxed equivalences preserve the relevant truth sets on $R_S(x)$.
    Totality, Comparison Transitivity, and Nonnegativity follow from the order on nonnegative sums.
    Monotonicity follows from
    $$R_S(x)\cap\sem{\varphi}\subseteq R_S(x)\cap\sem{\psi}\Longrightarrow s_x(\sem{\varphi})\le s_x(\sem{\psi}).$$
    The Boolean axioms, Normality, and the rules use the usual Boolean and modal clauses.

    For $\FC_m$, let $a_i=s_x(\sem{\varphi_i})$ and $b_i=s_x(\sem{\psi_i})$.
    Boxed balance implies $\sum_i a_i=\sum_i b_i$.
    Hence, if $a_i\ge b_i$ for $i<m$, then
    $$b_m-a_m=\sum_{i<m}(a_i-b_i)\ge0.$$
    On image-finite Kripke frames, use the same calculation with each successor counted once.

    The schemes $(\D)$, $(\T)$, $(\B)$, $(\4)$, and $(\5)$ have their usual soundness proofs, since $\Box$ and $\Diamond$ use only the support relation.
    On transitive Euclidean Kripke frames, $xRy$ implies $R(x)=R(y)$.
    Thus, all comparisons have the same truth value at $x,y$, which proves soundness of $\Pc_{\ge}$ and $\Pc_>$.
\end{proof}

\Needspace{10\baselineskip}
\subsection{Finite Guarded Stabilization}\label{app:finite-stabilization}

We use the following standard modal formulas \cite[Section~4.1]{BlackburnEtAl2001}.

\begin{lemma}[Modal inferences]\label{lem:modal-inferences}
    Each system considered here proves the following formulas.
    \begin{enumerate}
        \item
        $\Box\bigwedge_i\beta_i\leftrightarrow\bigwedge_i\Box\beta_i$ for every finite list.
        \item
        $\Diamond(\beta\vee\eta)\leftrightarrow(\Diamond\beta\vee\Diamond\eta)$.
        \item
        $(\Box\beta\wedge\Diamond\eta)\to\Diamond(\eta\wedge\beta)$.
    \end{enumerate}
    With $(\4)$, it also proves $\Diamond\Diamond\beta\to\Diamond\beta$.
\end{lemma}

\begin{proof}[Proof of \eqref{eq:finite-stabilization}]
    Let $\delta_i:=\Box(\gamma\to\alpha_i)\vee\Box(\gamma\to\neg\alpha_i)$, $E_j:=\bigwedge_{i=1}^j\delta_i$, and $P_j:=\gamma\wedge E_j$, with $E_0=\top$.
    We prove $\vdash_H\Diamond\gamma\to\Diamond P_j$ by induction on $j$.
    Every line below is a theorem of $H$.
    Propositional consequence abbreviates TAUT followed by Modus Ponens.

    For $j=0$, we have
    $$\begin{array}{@{}r@{\ }l@{\qquad}l@{}}
        1.&\gamma\to P_0&\text{TAUT}\\
        2.&\Diamond\gamma\to\Diamond P_0&\text{Diamond monotonicity, 1.}
    \end{array}$$

    Let $j<m$.
    In lines 4--8, fix $1\le i\le j$ and let $\zeta$ be either $\gamma\to\alpha_i$ or $\gamma\to\neg\alpha_i$.
    $$\begin{array}{@{}r@{\ }l@{\qquad}l@{}}
        3.&\Diamond\gamma\to\Diamond P_j&\text{Induction hypothesis}\\
        4.&\Box\zeta\to\delta_i&\text{TAUT}\\
        5.&\Box\Box\zeta\to\Box\delta_i&\text{Box monotonicity, 4}\\
        6.&\Box\zeta\to\Box\Box\zeta&(\4)\\
        7.&\Box\zeta\to\Box\delta_i&\text{Propositional consequence, 5, 6}\\
        8.&\delta_i\to\Box\delta_i&\text{Propositional consequence, both instances of 7}\\
        9.&P_j\to\Box E_j&\text{Propositional consequence, 8 and Lemma~\ref{lem:modal-inferences}(1).}
    \end{array}$$
    For $j=0$, line 9 uses Necessitation on $\top$.
    We now apply $\GS$ to the next comparison with the original guard $\gamma$.
    $$\begin{array}{@{}r@{\ }l@{\qquad}l@{}}
        10.&\neg\gamma\to(\gamma\to\alpha_{j+1})&\text{TAUT}\\
        11.&\Box\neg\gamma\to\Box(\gamma\to\alpha_{j+1})&\text{Box monotonicity, 10}\\
        12.&\neg\delta_{j+1}\to\Diamond\gamma&\text{Propositional consequence and duality, 11}\\
        13.&\Diamond\gamma\to\Diamond(\gamma\wedge\delta_{j+1})&\GS\\
        14.&[\Box E_j\wedge\Diamond(\gamma\wedge\delta_{j+1})]\to\Diamond P_{j+1}&\text{Lemma~\ref{lem:modal-inferences}(3), replacement}\\
        15.&(P_j\wedge\neg\delta_{j+1})\to\Diamond P_{j+1}&\text{Propositional consequence, 9, 12--14}\\
        16.&(P_j\wedge\delta_{j+1})\to P_{j+1}&\text{TAUT}\\
        17.&P_j\to(P_{j+1}\vee\Diamond P_{j+1})&\text{Propositional consequence, 15, 16}\\
        18.&\Diamond P_j\to\Diamond(P_{j+1}\vee\Diamond P_{j+1})&\text{Diamond monotonicity, 17}\\
        19.&\Diamond P_j\to(\Diamond P_{j+1}\vee\Diamond\Diamond P_{j+1})&\text{Propositional consequence, 18 and Lemma~\ref{lem:modal-inferences}(2)}\\
        20.&\Diamond P_j\to\Diamond P_{j+1}&\text{Propositional consequence, 19 and the dual of $(\4)$}\\
        21.&\Diamond\gamma\to\Diamond P_{j+1}&\text{Propositional consequence, 3, 20.}
    \end{array}$$
    Taking $j=m$ proves \eqref{eq:finite-stabilization}.
\end{proof}

\Needspace{12\baselineskip}
\subsection{Exact Frame Conditions}\label{app:exact-frame-conditions}

We prove the conditions in Table~\ref{tab:exact}.
The same constructions handle several of its rows.

\begin{proof}[Proof of Proposition~\ref{prop:exact-properties}]
    Let $(X,R,\pi)$ be an exact realization.
    Then $|R(a)|=\sum_{u\in W}S(\pi(a),u)$.
    This proves necessity for seriality and functionality.
    Reflexivity requires $S(x,x)>0$.
    If $xR_Sy$, choose $aRb$ of types $x,y$.
    Symmetry requires $yR_Sx$, while transitivity and Euclideanness imply $R(b)\subseteq R(a)$ and $R(a)\subseteq R(b)$, respectively.
    Counting each type gives the corresponding row inequalities.
    For confluence, suppose $xR_Sy$ and $xR_Sz$.
    Choose a copy $a$ of $x$.
    Choose $b,c\in R(a)$ of types $y,z$, respectively.
    A common successor projects to a common $R_S$-successor of $y,z$.

    We give the constructions first, then verify the two conditions involving reflexivity and transitivity together.
    \begin{enumerate}
        \item
        \textit{Unrestricted, serial, reflexive, and functional frames.}
        Let $N=\max(\{1\}\cup\{S(x,u)\mid x,u\in W\})$ and use copies $x_0,\ldots,x_{N-1}$ of every $x$.
        Give $x_i$ the successors $u_{(i+j)\bmod N}$ for $0\le j<S(x,u)$.
        The counts are exact.
        The row sums give seriality and functionality when required, and $S(x,x)>0$ includes the loop at $x_i$.

        \item
        \textit{Irreflexive and antisymmetric frames.}
        Use three layers of copies, each containing $N$ copies of every type.
        Give each $x$-copy in layer $i$ exactly $S(x,u)$ successors of type $u$ in layer $i+1$ modulo $3$.
        An edge changes layer, and two edges cannot return to the starting layer.
        Thus, there are no loops or pairs of opposite edges.

        \item
        \textit{Symmetric frames.}
        Begin with one copy of each world.
        In each round, fill the counts of the copies present at its beginning.
        For each missing successor of type $u$ at a copy $a$ of $x$, introduce a fresh copy $b$ of $u$ and add $aRb,bRa$.
        The return edge respects the bound because $S(u,x)>0$.
        Later rounds use fresh targets, so completed rows stay fixed.
        Each round is finite, and the union is a countable symmetric exact realization.

        \item
        \textit{Transitive, Euclidean, and confluent frames.}
        Use $N_u=\max(\{1\}\cup\{S(x,u)\mid x\in W\})$ ordered copies of each $u$.
        Give every $x$-copy the first $S(x,u)$ copies of $u$ as successors.
        The transitive and Euclidean row inequalities imply $R(b)\subseteq R(a)$ and $R(a)\subseteq R(b)$ along $aRb$.
        When the rows agree along support edges, both inclusions hold.
        Seriality follows from positive row sums.
        If the diagonal is positive and the rows agree along support edges, every positive $S(x,u)$ equals $S(u,u)$.
        Hence, $N_u=S(u,u)$ and every $u$-copy sees itself, which gives the equivalence-relation case.

        If $R_S$ is confluent and $aRb,aRc$, the types of $b,c$ have a common successor $u$.
        Both $b,c$ see the first $u$-copy.
        Thus, this construction also proves sufficiency for confluence alone.

        \item
        \textit{Reflexive transitive frames.}
        Suppose the realization is reflexive and transitive.
        Then (R) and (T) hold; let $d_u=S(u,u)>0$.
        If $aRb$ and their types lie in one support cluster $C$, their rows agree by (T).
        Since their successor sets are finite, transitivity and equality of all type counts imply $R(a)=R(b)$.
        Reflexivity then implies $bRa$.
        Hence, each cluster of copies over $C$ contains exactly $d_u$ copies of each $u\in C$.
        Among the successors of any copy of $x$, those of types in $C$ form a union of finitely many such clusters.
        Their number is $k_{x,C}$, proving (K).

        Conversely, assume (R), (T), and (K).
        By (T), rows in each $R_S$-cluster agree, so $k_{x,C}=1$ when $x\in C$.
        Moreover,
        $$xR_Sy\Longrightarrow k_{y,C}\le k_{x,C}$$
        for every cluster $C$.
        For each $C$, use $N_C=\max(\{1\}\cup\{k_{x,C}\mid x\in W\})$ disjoint sets $C_1,\ldots,C_{N_C}$, each containing $d_u$ copies of every $u\in C$.
        For a copy $a\in C_i$ of $x$, give $a$ all points of $C_i$ as successors.
        For every other cluster $D$, also give it all points of $D_1,\ldots,D_{k_{x,D}}$.

        The counts are exact by (K), and each point sees itself.
        If $aRb$ within $C_i$, their successor sets agree.
        Otherwise, suppose $b\in D_j$ has type $y$.
        Its successors in $D_j$ already belong to $R(a)$.
        Its successors in any other cluster form an initial segment contained in the one chosen for $a$, since $k_{y,E}\le k_{x,E}$.
        No such successor cluster is $C$, as distinct support clusters cannot form a cycle.
        Thus, $R(b)\subseteq R(a)$.

        \item
        \textit{Reflexive transitive confluent frames.}
        For each copy $a$, the induced relation on $R(a)$ is a finite preorder.
        Confluence at $a$ is equivalent to this preorder having a unique maximal cluster.
        By (5), an edge between distinct clusters of copies goes to a strictly greater support cluster.
        Conversely, if the support cluster of the type of $b\in R(a)$ is strictly below a cluster $D$, exactness gives $bRc$ for some copy $c$ of a type in $D$, and transitivity gives $aRc$.
        Hence, a cluster in $R(a)$ is maximal iff its support cluster is maximal.
        For a copy of $x$, the number of such clusters is $\sum_{C\text{ maximal}}k_{x,C}$.
        Thus, this sum must be $1$ for confluence, and the construction in (5) satisfies confluence when the sum is $1$ for every $x$.
        \qedhere
    \end{enumerate}
\end{proof}

\subsection{Least Extensions}\label{app:realization-scope}

The closure in Section~\ref{sec:extending-stage} uses single-conclusion rules.
The following proposition characterizes the universal conditions for which this is possible.

\begin{proposition}[Least extensions]\label{prop:least-extensions}
    For a universal first-order sentence $\Phi$ on $R$, the following are equivalent.
    \begin{enumerate}
        \item
        On every nonempty finite set, each relation having an extension satisfying $\Phi$ has a least such extension.
        \item
        On every nonempty finite set, intersections of two relations satisfying $\Phi$ also satisfy $\Phi$.
        \item
        $\Phi$ is equivalent to a finite set of single-conclusion rules.
    \end{enumerate}
\end{proposition}

\begin{proof}
    For $(1)\Rightarrow(2)$, let $F$ be the intersection of two relations satisfying $\Phi$.
    Its least extension is contained in both, and hence equals $F$.
    For $(2)\Rightarrow(1)$, intersect all extensions satisfying $\Phi$ on the given finite set.
    For $(3)\Rightarrow(2)$, the positive edge premises remain true in both relations, so their required edge belongs to both; equality tests are unchanged.

    For $(2)\Rightarrow(3)$, let $\Phi=\forall x_1\cdots\forall x_n\,\varphi$, with $\varphi$ quantifier-free and $n\ge1$.
    Fix a set of $j\le n$ points.
    The family of its relations satisfying $\Phi$ is finite and closed under intersections.
    It is therefore defined by finitely many propositional implications $\bigwedge F\to e$ or $\bigwedge F\to\bot$, where $F$ is a set of edges and $e$ is one edge \cite[p.~35]{KautzKearnsSelman1993}.
    Replace the point names by variables and add pairwise inequalities to the antecedent.
    Universally quantify these rules and repeat for $j=1,\ldots,n$.
    They say that every induced subframe on at most $n$ points satisfies $\Phi$.
    This is equivalent to $\Phi$: a tuple falsifying $\varphi$ already lies in such a subframe.
\end{proof}

\section{Infinite Counts}\label{app:infinite}

We briefly record the changes needed when successor sets may be infinite.
The weighted domains used for countermodels remain finite; only the entries may now be arbitrary cardinals.

Add $\Inf\varphi$ to the language, with
$$\M,x\models\Inf\varphi\iff s_x(\sem{\varphi})\ge\aleph_0.$$
Let $\Fin\varphi:=\neg\Inf\varphi$ and $d(\Inf\varphi):=1+d(\varphi)$.
Sums are cardinal sums.
We use the unrestricted base system $\Ki$ of \textcite[Section~5.1]{FuZhao2025}.
Its cancellation schemes apply to lists in which every formula has finite count.
Here we use the balance formula of Section~\ref{sec:pre}, which allows zero true formulas.
The finiteness premises ensure that all counts in the two lists are finite, so the cancellation calculation in Appendix~\ref{app:axioms} applies.
The other schemes govern finiteness and comparisons involving infinite counts.

\Needspace{5\baselineskip}
Two further schemes record the inclusions of successor sets.
\begin{itemize}
    \item
    $(\4_\infty):\Diamond\Inf\varphi\to\Inf\varphi$, for transitive frames.
    \item
    $(\5_\infty):\Inf\varphi\to\Box\Inf\varphi$, for Euclidean frames.
\end{itemize}
The first follows from $xRy\Rightarrow R(y)\subseteq R(x)$, and the second from the reverse inclusion.
Table~\ref{tab:infinite-systems} defines the extended systems.

\begin{table}[H]
    \centering
    \begin{tabular}{@{}lll@{}}
        \toprule
        System & Added to $\Ki$ & Frame condition\\
        \midrule
        $\Ki$ & --- & Unrestricted\\
        $\Bi$ & $(\B)$ & Symmetric\\
        $\Ei$ & $(\5)+\CA+(\5_\infty)$ & Euclidean\\
        $\Hi$ & $(\4)+\GS+(\4_\infty)$ & Transitive\\
        \bottomrule
    \end{tabular}
    \caption{Systems for arbitrary successor sets.}\label{tab:infinite-systems}
\end{table}

We extend the filtration of Section~\ref{sec:model} to $\Lang_{\#,\infty}$.
The finite-subset axiom and Necessitation allow replacement of provably equivalent formulas under $\Inf$.
In the induction for Lemma~\ref{lem:finite-records}, the additional formulas at each step are $\Inf\rho$, one for each representative $\rho$ at the preceding depth.
Thus, the list of formulas used at each step is still finite.
For $X\in W_1$, define $F_X:=\{A\in B_n\mid\Fin\varphi_A\in^*X\}$, the set of events recorded as having finite count.

\begin{lemma}[Cardinal representation]\label{lem:infinite-measure}
    For each $X\in W_1$, there is a finitely additive $\mu_X:B_n\to\Card$ such that $A\succeq_X B\iff\mu_X(A)\ge\mu_X(B)$ and $\mu_X(A)<\aleph_0\iff\Fin\varphi_A\in^*X$ for all $A,B\in B_n$.
\end{lemma}

\begin{proof}
    As in Lemma~\ref{lem:measure}, $\succeq_X$ is a monotone total preorder.
    The finiteness axioms make $F_X$ an ideal of $B_n$, and guarded cancellation applies to balanced lists from $F_X$.
    The infinity axioms put every event outside $F_X$ strictly above every event in $F_X$.
    They also give $A\succeq_X B\cup C$ whenever $A\notin F_X$, $A\succeq_X B$, and $A\succeq_X C$.
    Hence, the representation follows from \textcite[Theorem~15]{FuZhao2025}, based on \textcite[Theorem~3.8]{DingHarrisonTrainorHolliday2020}.
\end{proof}

Choose equal measures whenever both the orders and the ideals agree.
In the weight assignment, use $(D/q_X(A_Y))\cdot\mu_X(A_Y)$ for each positive entry.
Its total on an event $A$ is still $D\mu_X(A)$.
Multiplication by a positive integer preserves cardinal comparisons and finiteness, so Lemma~\ref{lem:weightedtruth} also holds for $\Inf$.

\begin{theorem}[Completeness]\label{thm:infinite-completeness}
    In $\Lang_{\#,\infty}$, each system in Table~\ref{tab:infinite-systems} is sound and weakly complete for its stated class of Kripke frames.
\end{theorem}

\begin{proof}
    Soundness and completeness of $\Ki$ are proved by \textcite[Section~5]{FuZhao2025}.
    The proofs for $\GS$ and $\CA$ in Section~\ref{sec:pre} also apply to cardinal counts, and $(\4_\infty)$ and $(\5_\infty)$ are sound by the inclusions noted above.
    For completeness, use Lemma~\ref{lem:infinite-measure} and repeat Section~\ref{sec:complete} with the following changes.
    \begin{enumerate}
        \item
        \textit{Choose successors and change weights.}
        Use the same $W^*$ and successor relations as in Section~\ref{sec:complete}.
        The scheme $(\4_\infty)$ carries $\Inf\varphi_A$ backwards along $R_1$-paths, and $(\5_\infty)$ carries it forwards along $E\subseteq R_1$.
        Thus, $F_X$ is constant on each $R_1^+$-cluster in the transitive case and on $C^*$ in the Euclidean case.
        Together with $\GS$ or $\CA$, respectively, this gives equal measures wherever the finite proofs require equal rows.

        Let $L=R_{S^*}^{-1}$ in the transitive case and $L=R_{S^*}$ in the Euclidean case.
        If $XLY$ and $S^*(X,U)$ is infinite, then $YQU$ by inclusion of supports.
        Also, the weight assignment gives $\Inf\varphi_{A_U}\in^*X$, which propagates to $Y$ along $L$.
        Hence, $S^*(Y,U)$ is infinite.

        The rescaling of Lemma~\ref{lem:rescale} now extends to cardinal rows.
        At each class, the lower bounds for its finite entries are finite, so a positive integer multiplier suffices.
        Replace its distinct infinite values by cardinals above those in earlier rows, keeping their order.
        These changes preserve all comparisons and finiteness tests.
        Let $S'$ be the resulting matrix; in the unrestricted and symmetric cases, use $S'=S^*$.

        \item
        \textit{Realize the counts.}
        For the unrestricted, transitive, and Euclidean cases, use the ordered copies of Appendix~\ref{app:exact-frame-conditions} with ordinal indices.
        Each copy of $x$ sees the first $S'(x,u)$ copies of $u$.
        The same row inequalities ensure transitivity or Euclideanness.
        For symmetry, use fresh copies and return edges as before, adding $\kappa$ fresh copies for an unmet infinite count $\kappa$.
        Countably many rounds suffice.
        The counting identity of Lemma~\ref{lem:copy-realization} still holds for cardinal sums, so truth is preserved also for $\Inf$.
        Hence, the realization supplies a Kripke countermodel.
        \qedhere
    \end{enumerate}
\end{proof}

For the decision procedure, we need only the order of the finitely many infinite entries of a countermodel matrix.

\begin{theorem}[Decidability]\label{thm:infinite-decidability}
    For each frame class in Table~\ref{tab:infinite-systems}, validity and satisfiability are decidable both in $\Lang_{\#,\infty}$ and in $\Lang_\#$.
\end{theorem}

\begin{proof}
    If a countermodel matrix uses $r$ distinct infinite cardinals, replace them in increasing order by the first $r$ infinite cardinals.
    A finite sum with an infinite summand equals its largest summand, so this preserves comparisons, finiteness tests, and row inequalities.
    Alternate proof search with a search through these matrices using the entry tests of Section~\ref{sec:decidable}.
    Every matrix passing the tests has the required realization, and Theorem~\ref{thm:infinite-completeness} supplies one that refutes each underivable formula.
    Hence, validity is decidable, and satisfiability reduces to invalidity of the negation.
    The same procedure works on the sublanguage $\Lang_\#$.
\end{proof}

\printbibliography
\end{document}